\documentclass[trackchanges]{aastex701}   

\usepackage{amsmath}
\usepackage{makecell}
\usepackage{siunitx}
\usepackage{multirow}
\usepackage{pifont}
\usepackage[document]{}
\usepackage{graphicx}
\usepackage{cancel}
\usepackage{tikz}
\usetikzlibrary{positioning, shapes, arrows.meta}
\usepackage{booktabs}
\usepackage{txfonts}
\usepackage{ulem}
\usepackage{siunitx}
\usepackage{graphicx}

\begin{document}

\title{Spectral-Line Decomposition and Beam-Dilution Effects on the H{\sc i} Linewidth–Size Relation}

\author[orcid=0000-0003-2713-0211]{Atanu Koley}
\altaffiliation{FONDECYT Postdoctoral Fellow}
\affiliation{Departamento de Astronom\'{i}a, Universidad de Concepci\'{o}n,
Casilla 160-C, Concepci\'{o}n, Chile}
\email[show]{atanuphysics15@gmail.com}


\begin{abstract}

The neutral hydrogen (H{\sc i}) 21-cm line is a powerful tracer of the physical properties of the neutral interstellar medium (ISM) in both the Milky Way and external galaxies. Joint H{\sc i} emission–absorption studies, combining absorption measurements toward background quasars with corresponding emission spectra, provide valuable constraints on the physical conditions of the neutral ISM. However, differences in angular resolution between emission and absorption observations can introduce beam-dilution effects, potentially biasing the derived physical properties of individual gas components, particularly those associated with small-scale structures. In this work, we use realistic models of turbulent velocity, density, and temperature fields to generate synthetic H{\sc i} emission–absorption spectra and investigate how spectral line decomposition and beam dilution affect the linewidth–size relation derived from joint emission–absorption observations. We find that spectral line decomposition and beam dilution can significantly alter the derived properties of small-scale gas components, consequently affecting the linewidth–size relation at smaller length scales which is commonly observed in current H{\sc i} emission-absorption combined studies. 
Our results highlight the importance of obtaining H{\sc i} emission observations at angular resolutions comparable to those of the background continuum sources to mitigate at least the beam dilution effect. Future observations with the Square Kilometre Array (SKA) and/or the next-generation Very Large Array (ngVLA) may provide an opportunity to overcome this limitation for H{\sc i} and obtain more reliable measurements of the physical properties and turbulent structure of the neutral ISM.

\end{abstract}

\keywords{\uat{Interstellar dynamics} {839} --- \uat{Interstellar medium}{847} --- \uat{H{\sc i} line emission}{1335} ---  \uat{Interstellar atomic gas}{1544} }


\section{Introduction}

\label{section_1}
The neutral hydrogen (H{\sc i}) 21-cm line has been widely used for several decades to investigate the physical and kinematic properties of the neutral interstellar medium (ISM) in our Galaxy and external galaxies \citep{1977ApJ...211L..77D,1979ApJ...228..465D,2003ApJS..145..329H,2004JApA...25..143M,2013MNRAS.436.2352R,2018ApJS..238...14M}. The neutral ISM is broadly classified into three thermal phases: the cold neutral medium (CNM), the warm neutral medium (WNM), and the thermally unstable medium (UNM). These phases exhibit substantial variations in their densities, temperatures, and characteristic sizes, spanning more than two orders of magnitude \citep{2003ApJ...586.1067H,2003ApJ...587..278W,2013MNRAS.436.2366R,2026arXiv260510711K}. Nevertheless, they can coexist within a relatively narrow range of thermal pressure ($P_{\rm th} \sim 10^{3.2}-10^{4.0}$ K cm$^{-3}$) \citep{2011ApJ...734...65J}.\\

H{\sc i} emission observations provide information about the total H{\sc i} column density along a line of sight, assuming optically thin emission, as well as the properties of individual gas components. These properties include the full width at half maximum ($\Delta v_{\rm FWHM}$), central velocity ($v_{\rm c}$), peak brightness temperature ($T_{\rm B,peak}$), and H{\sc i} column density [$N$(H{\sc i})] \citep[and references therein]{KalberlaHaud2018}. Similarly, H{\sc i} absorption observations provide the fitted parameters of individual gas components, including $\Delta v_{\rm FWHM}$, $v_{\rm c}$, and peak optical depth ($\tau_{\rm peak}$) \citep{2013MNRAS.436.2366R}. However, combining emission and absorption observations provides additional physical information that cannot be obtained from either technique alone. In particular, joint emission--absorption studies allow the determination of the H{\sc i} column density without assuming optically thin emission, the spin temperature ($T_{\rm s}$), and, under appropriate conditions, an estimate of the kinetic temperature ($T_{\rm k}$). These studies also provide the column-density-weighted harmonic mean spin temperature ($T_{\rm s,mean}$) along a line of sight and the total H{\sc i} column density [$N$(H{\sc i})$_{\rm tot}$] \citep{2003ApJ...586.1067H,2013MNRAS.436.2366R,2018ApJS..238...14M}.\\

In joint H{\sc i} emission--absorption studies, absorption spectra are obtained toward distant background quasars, while the corresponding emission spectra are measured along the same lines of sight by interpolating from the nearby lines of sight. The absorption features arise from H{\sc i} gas located in front of the background continuum sources. Since the angular sizes of background quasars are typically very small (from milliarcseconds to arcseconds) \citep{1999A&A...342..378G,2017A&A...606A..15C}, their absorption spectra can be observed using either interferometric or single-dish telescopes without spatial filtering effect. However, single-dish observations can suffer from contamination by H{\sc i} emission within the telescope beam, which must be accounted for when extracting the absorption spectra. On the other hand, H{\sc i} emission observations are generally performed using single-dish telescopes because of their high surface-brightness sensitivity and ability to detect diffuse emission that may be resolved out by interferometric observations. Such diffuse gas can also be detected in absorption, provided that the background continuum sources are sufficiently bright and the telescope sensitivity and spectral baseline stability are adequate \citep{2003ApJS..145..329H}.\\

Joint H{\sc i} emission--absorption studies have been used extensively over the past several decades to investigate the physical properties of the neutral ISM through various large-scale surveys \citep{2003ApJS..145..329H,2014ApJ...793..132S,2018ApJS..238...14M}. However, several observational limitations can affect the physical parameters derived from these studies. One important limitation arises from the difference in angular resolution between the emission and absorption observations. H{\sc i} emission spectra are often obtained using single-dish telescopes with relatively large beam sizes compared to the angular sizes of the background quasars. Consequently, individual H{\sc i} clouds, particularly those with characteristic sizes ranging from a few AU to sub-parsec scales \citep{2005A&A...436L..53B,2005ApJ...631..371S}, may remain spatially unresolved within the emission beam. Several previous observational studies have identified small-scale gas cloud structures spanning scales from sub-parsec to AU scales. However, the physical mechanisms responsible for their formation remain poorly understood and are still the subject of active research \citep{2005ApJ...631..371S,2005A&A...436L..53B,2010ApJ...722..395B}. For these small gas cloud components, the emission from these compact structures is beam diluted that may lead to the reduction in the observed peak brightness temperature ($T_{\rm B,peak}$). When combined with the absorption optical depth measured along the quasar's line of sight, this reduced brightness temperature can lead to an underestimation of the derived spin temperature ($T_{\rm s}$). Consequently, the inferred non-thermal velocity dispersion ($\sigma_{\rm nth,1D}$) can be overestimated, while the derived column density of individual gas components [$N$(H{\sc i})] can be underestimated \citep{2025AJ....169..284C,2026arXiv260821115C}.\\


Another important consideration is the range of spatial scales probed by joint emission--absorption observations. The observed non-thermal velocity dispersion (\(\sigma_{\rm nth,1D}\)), commonly used to investigate turbulent motions in the neutral ISM, can be affected by the finite spatial resolution of absorption observations. In particular, structures smaller than the projected size of the background quasars cannot be spatially distinguished. Consequently, the measured non-thermal velocity dispersion at small spatial scales may not faithfully represent the intrinsic turbulent velocity fluctuations on those scales. Furthermore, in a turbulence-dominated medium, the observed emission spectrum represents the superposition of emission from spatially distinct regions along the line of sight, weighted by their respective intensities. Similarly, absorption spectra can contain contributions from multiple gas structures along the line of sight, with their contributions to the optical depth weighted by the H{\sc i} density and spin temperature. In both cases, different structures may overlap in velocity space, producing spectral blending. Consequently, multi-Gaussian decomposition may not reliably identify individual physical structures or recover their intrinsic properties, particularly when multiple structures contribute to the same spectral feature. These effects can introduce uncertainties in the inferred non-thermal velocity dispersion and potentially produce an apparent departure from the expected turbulence scaling relation at small length scales. Nevertheless, turbulence is generally expected to exhibit power-law scaling in both density and velocity fluctuations down to the dissipation scale, which may extend to AU scales or even smaller \citep{1981Natur.291..561A,1995ApJ...443..209A,2010MNRAS.404L..45R,2012ApJ...749..144R,2022MNRAS.511.4480L,2024A&A...690L...5P,2025A&A...702A.133K}.\\

This behavior was noted by \cite{2008MNRAS.387L..18R} and subsequently \cite{2023PASA...40...46K} using large-scale H{\sc i} emission--absorption surveys \citep{2003ApJ...586.1067H,2014ApJ...793..132S,2018ApJS..238...14M}. These studies examined the turbulence scaling relation using physical parameters derived from joint emission--absorption observations and reported a departure from the power-law behavior at length scales below approximately 0.40 pc. However, the observational data alone did not allow the underlying cause of this behavior to be identified. This limitation arose primarily from four factors. First, the H{\sc i} emission spectra were not available at angular resolutions comparable to those of the absorption observations. Second, high-angular-resolution H{\sc i} emission-absorption observations, which could resolve structures on scales smaller than those probed by the background continuum sources, were not readily available along the same lines of sight. Third, fitted Gaussian components may not necessarily correspond to individual turbulent structures, as emission from multiple regions along the line of sight can blend in velocity space and there is no way to examine this effect observationally. And finally, the turbulence scaling relation was investigated using the observed thermal pressure distribution of the neutral ISM adopted from \cite{2011ApJ...734...65J}, which spans a range of approximately $10^{3.2}-10^{4.0}$ K cm$^{-3}$ with a median value of 3800 K cm$^{-3}$. Therefore, the relative contributions of beam dilution, finite spatial resolution, spectral blending, and thermal-pressure variations to the observed departure from the turbulence scaling relation remained unclear.\\

To investigate these effects, in this work, we generate synthetic H{\sc i} emission--absorption spectra using realistic turbulent velocity and density fields, together with the observed thermal pressure distribution of the neutral ISM \citep{2011ApJ...734...65J}. We generate absorption spectra at the native spatial resolution of the simulation and emission spectra at native and coarser spatial resolutions to examine the effects of spectral blending and beam dilution. We also investigate the influence of thermal-pressure variations by considering both fixed and spatially varying thermal-pressure distributions. This approach allows us to independently examine the contributions of beam dilution, spatial resolution, spectral blending, and thermal-pressure variations to the derived physical properties of individual H{\sc i} components and the resulting turbulence scaling relation. We further compare our results with the observational findings of \cite{2008MNRAS.387L..18R} and \cite{2023PASA...40...46K} to investigate the origin of the observed departure from the power-law behavior at small length scales.\\

This paper is organized as follows. In Sect. \ref{section_2}, we present the H{\sc i} observational data adopted from previous studies that reported a departure from the turbulence scaling relation at small length scales. In Sect. \ref{section_2_0}, we describe the numerical model and simulation setup. In Sect. \ref{section_3}, we present the generation of synthetic H{\sc i} emission--absorption spectra. In Sect. \ref{section_4}, we describe the multi-Gaussian decomposition of the emission and absorption spectra along 80 different lines of sight. In Sect. \ref{section_5}, we investigate the relationship between the non-thermal velocity dispersion and the characteristic length scale. In Sect. \ref{section_6}, we compare our simulation results with previous observational findings. In Sect. \ref{section_7}, we discuss the implications of our results, and in Sect. \ref{section_8}, we present our conclusions.\\

\section{Data Acquisition}\label{section_2}

We compiled fitted parameters of H{\sc i} emission--absorption components from four previous observational studies: the all-sky \textit{Millennium} survey (hereafter HT03) \citep{2003ApJS..145..329H,2003ApJ...586.1067H}, the all-sky \textit{SPONGE} survey (hereafter CEM18) \citep{2018ApJS..238...14M}, and the studies of \cite{2014ApJ...793..132S} (hereafter SS14) and \cite{2019ApJ...880..141N} (hereafter HN19). While the HT03 and CEM18 surveys  cover large portions of the sky, the latter two studies of SS14 and HN19 focus on the regions surrounding six giant molecular clouds (GMCs): Perseus, Taurus, California, Rosette, Mon OB1, and NGC 2264. From these studies, we selected only those H{\sc i} components detected in both emission and absorption and the derived spin temperature ($T_{\rm s}$) is lower than the corresponding upper limit on the kinetic temperature ($T_{\rm k,max}$). These absorption components are predominantly associated with CNM and lower-temperature UNM clouds. Owing to the limited sensitivity of current telescopes, the WNM gas is generally too faint to be detected in absorption. Our final sample comprises 192 components from the HT03 survey, 196 from the CEM18 survey, 106 and 182 components from the studies of SS14  and HN19 respectively. These observational samples are used as reference datasets for comparison with the turbulent scaling relations derived from our synthetic H{\sc i} emission--absorption spectra.\\

\section{Numerical Model and Simulation Setup}\label{section_2_0}
We generate synthetic H{\sc i} emission-absorption spectra using a cubic simulation domain of size $5~\mathrm{pc}$, discretized on a $512^3$ grid, corresponding to a spatial resolution of approximately $2000~\mathrm{AU}$. The spectral resolution was 0.18 km s$^{-1}$, with a velocity coverage ranging from $-40$ to $+40$ km s$^{-1}$. This spectral resolution is sufficient to resolve the small narrow H{\sc i} gas components and similar to the studies of \cite{2011ApJS..194...20P,2014ApJ...793..132S}. A statistically generated, purely compressive (longitudinal) turbulent velocity field is constructed in Fourier space with a Burgers-like power spectrum, $P(k)\propto k^{-4}$, where $k$ is the wave vector \citep{BURGERS1948171}. The compressive nature of the velocity field is ensured by assigning the velocity modes parallel to the wavevector, $\tilde{\mathbf{v}}(\mathbf{k})=\hat{\mathbf{k}}\phi(\mathbf{k})$, so that the velocity field contains no solenoidal (transverse) component. Here, $\phi(\mathbf{k})$ is the complex scalar amplitude of the velocity mode at wavevector $\mathbf{k}$, which determines the magnitude and phase of the corresponding Fourier component. The turbulent velocity field is subsequently transformed to real space and normalized to a target volume-averaged three-dimensional RMS velocity $\sigma_{\rm nth,3D}$ of $3.30\ \mathrm{km\,s^{-1}}$, which characterizes the entire simulation box rather than any particular spatial scale. We adopt this particular value of $\sigma_{\rm nth,3D}$ based on the observed scaling relation between the non-thermal velocity dispersion ($\sigma_{\rm nth,1D}$) and the characteristic length scale ($L_{\text{los}}$) in the CNM and the lower temperature range of UNM phase, as reported by \cite{2003ApJ...587..278W,2023PASA...40...46K,2025A&A...694L..11K}. The construction of the velocity power spectrum ($P(k)$) and spatial distribution of the turbulent velocity fields ($v_x$, $v_y$, and $v_z$) for three different slices along the line of sight ($z$ direction) are discussed in Appendix \ref{Appendix_1}. We did not introduce the effects of magnetic fields on the power spectrum, which leads to anisotropy in the power spectrum along directions parallel and perpendicular to the magnetic field \citep{1994ApJ...432..612S,1995ApJ...438..763G,2007ApJ...666L..69K,2026ApJ..1007..138H}. After constructing the velocity fields, we calculated the local velocity compression field ($\nabla \cdot \mathbf{v}$), with converging flows associated with density enhancements and diverging flows associated with density decrements. We then imposed a log-normal density probability distribution function (PDF), motivated by the approximately log-normal column-density PDFs observed in the neutral ISM \citep[and references therein]{2026arXiv260510711K}, which we have shown in Appendix \ref{Appendix_5}. In a turbulence-dominated medium, both the number density and column density exhibit approximately log-normal distributions, as the sum of log-normal distributions can also be approximated by a log-normal distribution. In this way, the density ($n$) and turbulent velocity ($v$) fields are coupled through the local velocity compression, such that converging and diverging flows correspond to density enhancements and decrements, respectively. For constructing the kinetic temperature ($T_{\text{k}}$) distribution, we considered two different thermal-pressure conditions in the simulations: (a) a spatially varying thermal-pressure distribution based on the density-weighted thermal pressure derived from the observational results of \cite{2011ApJ...734...65J}; and (b) a constant thermal pressure ($P_{\rm th}$) set to the median value of the same observational distribution. The observed thermal pressure profile and the adopted range of thermal pressure values for the present study are discussed in Appendix \ref{Appendix_4}.  By imposing these two thermal-pressure conditions on the simulated density field, we obtained two distinct sets of kinetic temperature distributions within the simulation box. However, constructing the synthetic H{\sc i} emission--absorption spectra requires the spin temperature ($T_{\rm s}$). We obtain $T_{\rm s}$ following the analytical work of \cite{2001A&A...371..698L}, which relates $T_{\rm s}$ to $T_{\rm k}$ through the thermal pressure of the neutral ISM and the effect of Lyman-$\alpha$ radiation. In the presence of strong Lyman-$\alpha$ radiation, $T_{\rm s}$ approaches $T_{\rm k}$, whereas in the absence of sufficient Lyman-$\alpha$ radiation, $T_{\rm s}$ is less than $T_{\rm k}$ \citep{1958PIRE...46..240F,2020ApJS..250....9S}. As most of the gas in the simulation box is in the CNM or UNM phase, WF effect is expected to be less prominent. Therefore, we adopt the latter case, in which the influence of the WF is minimal, as our fiducial model. We do not expect this choice to significantly alter our final results. A detailed description of the constructions of density and temperature (both spin and kinetic temperatures) fields are discussed in Appendices \ref{Appendix_2} and \ref{Appendix_3}.\\

\begin{figure*}[!htb]
\centering
\includegraphics[width=7.2in,height=3.4in,angle=0]{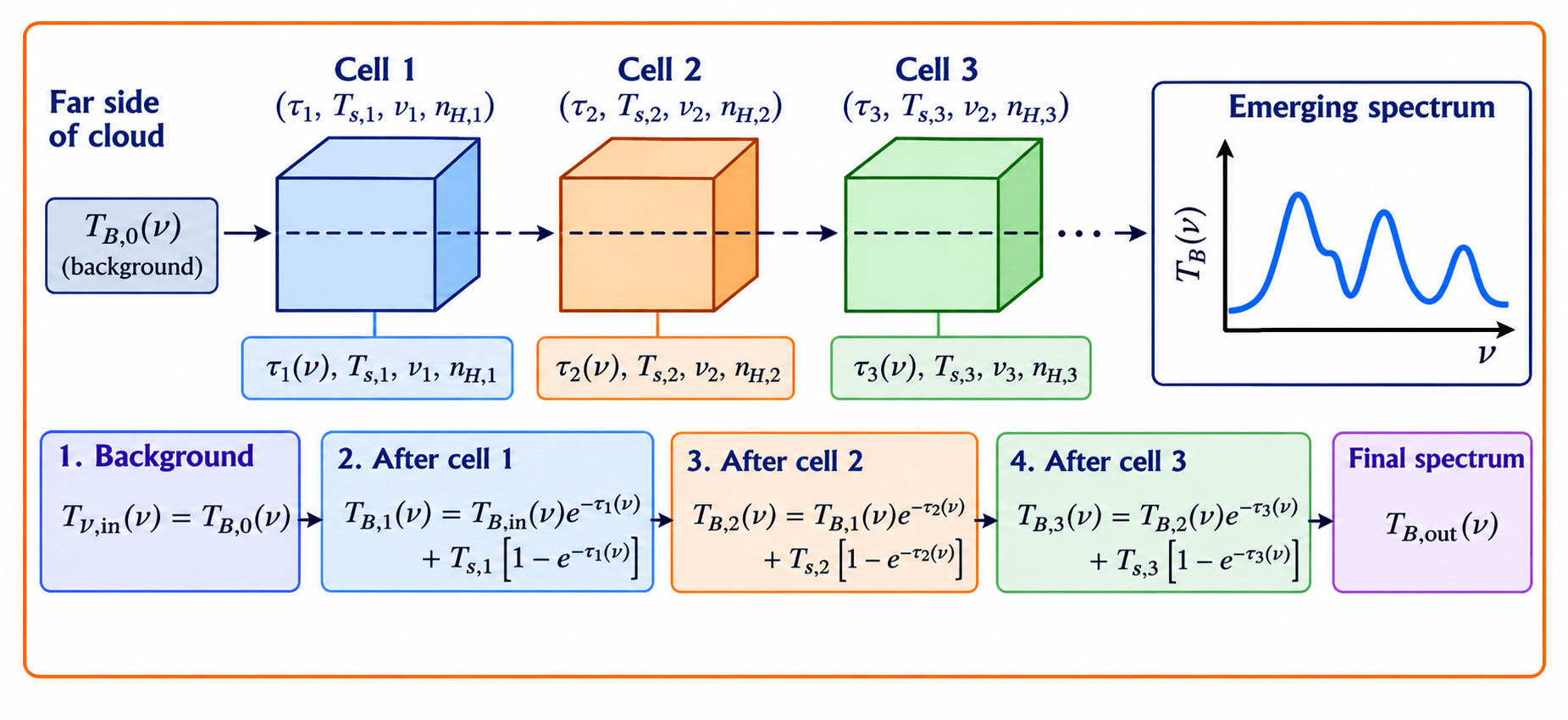}
\caption{Schematic illustration of the radiative transfer calculation used to generate synthetic H{\sc i} emission spectra. The line of sight passes through a sequence of computational cells, each characterized by its H{\sc i} density ($n_{\text{HI,i}}$), temperature ($T_{\text{s,i}}$), and line-of-sight velocity ($v_{\text{i}}$). The emission and absorption contributions from individual cells are combined sequentially, accounting for the optical depth and the attenuation of radiation from background cells by foreground gas. This procedure produces the emergent H{\sc i} brightness-temperature ($T_{\text{B}}$) spectra as functions of velocity ($v$).}
\label{fig_1}
\end{figure*}

\section{Generation of Synthetic Emission$-$Absorption Spectra}\label{section_3}
Synthetic H{\sc i} emission-absorption spectra (both for variable and fixed $P_{\text{th}}$) are then constructed by performing radiative transfer through the three-dimensional velocity, density, and temperature fields along each  line of sight. For a given velocity channel, the H{\sc i} column density associated with each spatial cell ($N_{\rm HI,i}$) is calculated from its local volume  density ($n_{\rm HI,i}$) and physical cell size ($\Delta s$), $N_{\rm HI,i} =n_{\rm HI,i}\Delta s$. The local H{\sc i} line profile is represented by a Gaussian  centered at the line-of-sight velocity of the cell. Its velocity dispersion includes the thermal Doppler broadening determined from the kinetic temperature, $\sigma_{\rm th,1D_i}=\sqrt{k_{\rm B}T_{\rm k,i}/m_{\rm H}}$, together with the prescribed non-thermal/turbulent velocity dispersion ($\sigma_{\rm nth,1D_i}$), such that the total velocity dispersion ($\sigma_{\rm tot,1D_i}$) is related by the formula: $\sigma_{\rm tot,1D_i}^2=\sigma_{\rm th,1D_i}^2+\sigma_{\rm nth,1D_i}^2$. Here, $T_{\rm k,i}$ is the kinetic temperature of the $i^{\text{th}}$ cell, $k_{\text{B}}$ is the Boltzmann constant which is 1.38 $\times$ 10$^{-16}$ erg K$^{-1}$, and $m_{\text{H}}$ is the hydrogen mass = 1.67 $\times$ 10$^{-24}$ g. The turbulent contribution to the H{\sc i} line broadening arises naturally from the spatially correlated line-of-sight velocity field. The velocity differences between cells reflect the macroscopic turbulent motions on the spatial scales represented in the simulation, including the effects of the velocity correlations associated with the turbulent eddies. Within each cell, microscopic thermal motions introduce an additional Doppler broadening determined by the local kinetic temperature. The thermally broadened line profiles, centered at the local line-of-sight velocities, are then combined through radiative transfer along the line of sight. Consequently, the emergent H{\sc i} line profile incorporates both thermal broadening and broadening associated with the distribution of turbulent velocities. The optical-depth profile of each cell is then constructed from its H{\sc i} column density, spin temperature, and velocity width:

\begin{equation}
\tau_{\text{i}}(v) = \frac{ N_{{\rm HI,i}}~exp\biggl[-\frac{(v-v_{{\rm i}})^2}{2\sigma_{\rm th,1D_i}^2}\biggl]}{1.823\times 10^{18} \times \sqrt{2\pi} \times T_{{\rm s,i}} \times \sigma_{\rm th,1D_i}}.
\end{equation}

The optical depth can then be summed across all cells independently to obtain the resulting absorption profile ($\tau (v)$) along a line of sight. On the other hand, the emission cannot be added independently across successive cells along a line of sight. Starting with the background intensity ($T_{\rm B,in}$), the brightness temperature after passage through each successive H{\sc i} cell is calculated as:

\begin{equation}
T_{\rm B,out}(v)=T_{\rm B,in}(v)\exp[-\tau_{\text{i}}(v)]+T_{{\rm s,i}}[1-\exp(-\tau_{\text{i}}(v))].  
\end{equation}

Thus, emission produced by gas located behind a foreground cloud is attenuated by the foreground optical depth, while the foreground gas simultaneously contributes its own 21-cm emission. The final spectrum emerging from the last cell therefore contains the combined effects of emission, absorption, self-absorption, thermal broadening, turbulent broadening, and the spatially varying line-of-sight velocity field. Repeating this calculation for all velocity channels and lines of sight produces the synthetic H{\sc i} brightness-temperature ($T_{\text{B}} (v)$) cube.\\

Here we note that, several previous studies \citep[][and references therein]{2003ApJ...593..831M,2024MNRAS.527.8475B} have approximated the unresolved subgrid turbulent velocity dispersion by estimating the velocity gradients between neighboring grid cells and incorporating them as an additional internal turbulent broadening within individual cells. Although this provides a practical prescription for accounting for unresolved turbulent motions, it may have an important limitation. A large velocity difference between neighboring cells does not necessarily represent unresolved internal turbulence within a single coherent structure. In particular, neighboring cells may lie at the boundaries of distinct coherent velocity structures, where their velocity difference can be relatively large without reflecting the internal turbulent velocity dispersion of either structure. Consequently, interpreting the entire cell-to-cell velocity difference as an additional subgrid turbulent contribution may overestimate the internal turbulent broadening.\\

In our simulation, the median absolute velocity difference between neighboring cells along the line of sight is \(0.159\) km s\(^{-1}\), with an RMS value of \(0.236\) km s\(^{-1}\). Even at a relatively low kinetic temperature of \(T_{\rm k}=10\) K, the thermal velocity dispersion of H{\sc i} is approximately \(0.287\) km s\(^{-1}\). Thus, the typical velocity differences between neighboring cells are comparable to or smaller than the thermal width. Their individual thermally broadened profiles therefore naturally overlap when summed to construct the synthetic spectrum, with the velocity differences contributing to the resulting linewidth. We consequently do not introduce an additional subgrid turbulent broadening term based on neighboring-cell velocity differences, as this could lead to double-counting of the resolved turbulent motions.\\

\begin{figure*}[!ht]
\centering
\includegraphics[width=3.5in,height=2.7in,angle=0]{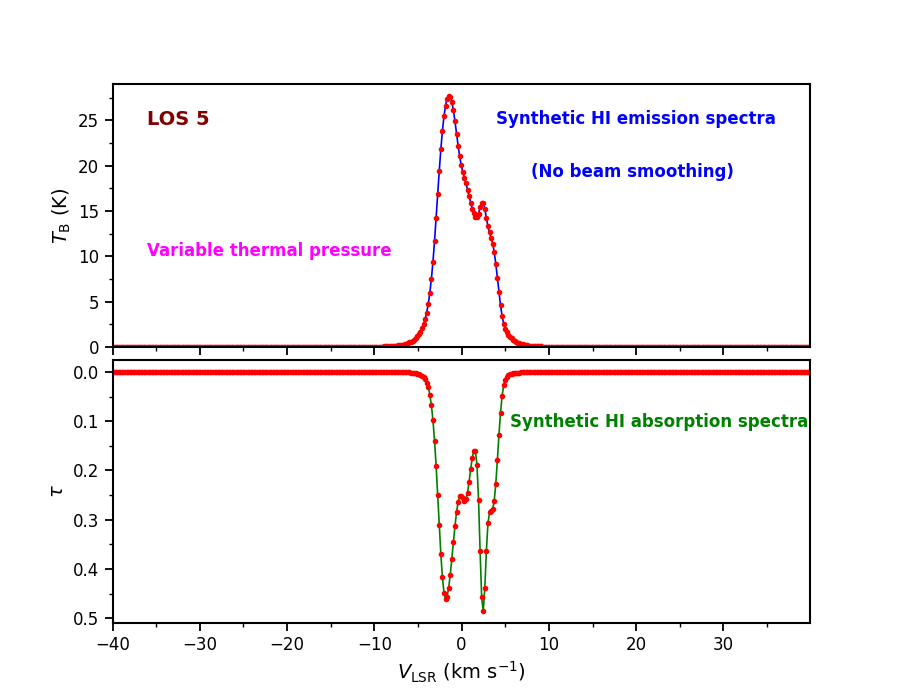}
\includegraphics[width=3.5in,height=2.67in,angle=0]{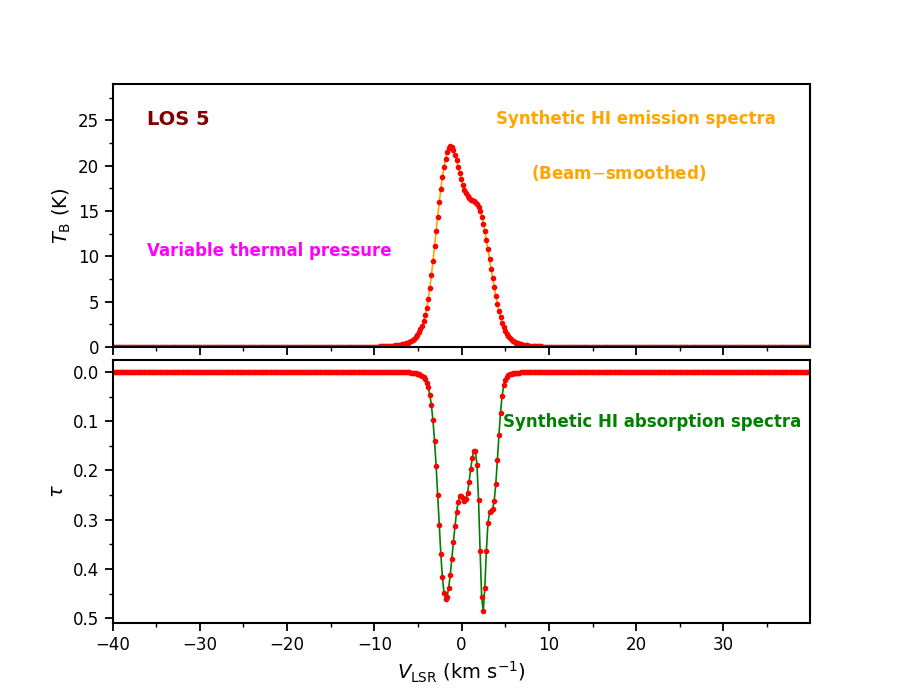}\\
\includegraphics[width=3.5in,height=2.7in,angle=0]{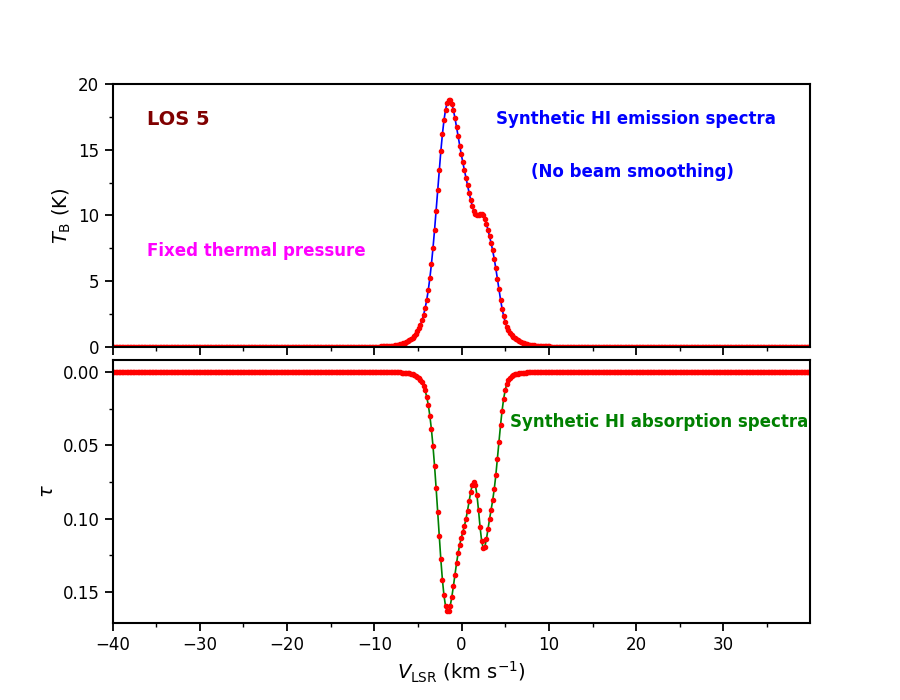}
\includegraphics[width=3.5in,height=2.67in,angle=0]{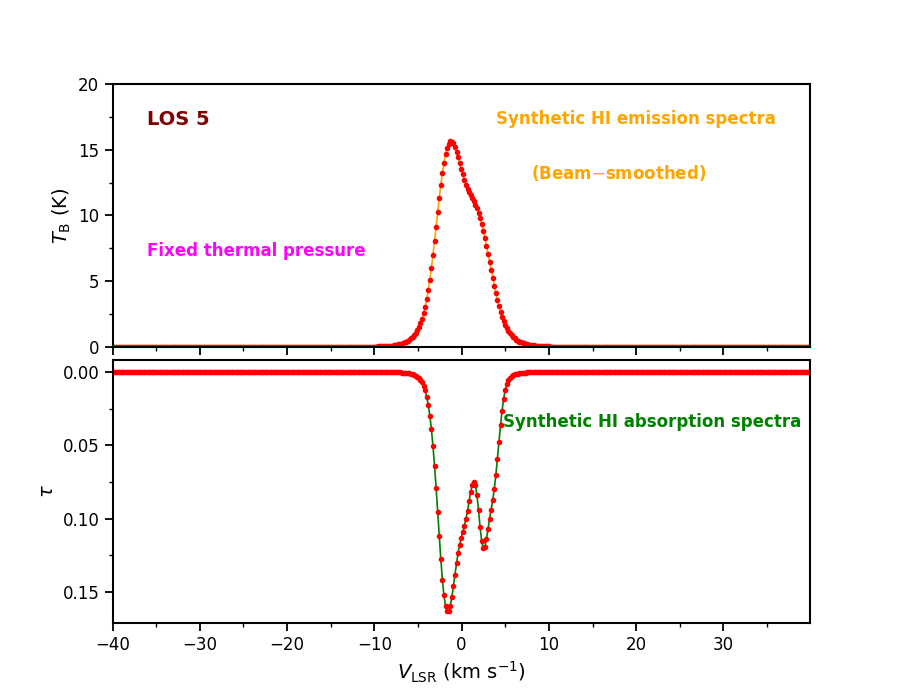}\\
	\caption{Upper panel: Synthetic H{\sc i} emission and absorption spectra along a single line of sight (LOS 5), shown without ($\sim$ 0.01 pc) and with beam smoothing ($\sim$ 0.15 pc) of the emission spectra in case of variable thermal pressure ($P_{\text{th}}$). The red points represent the synthetic emission and absorption data, while the blue, orange, and green solid lines show the interpolated emission and absorption spectra, respectively. The beam-smoothed emission spectrum clearly shows a decrease in peak brightness temperature due to the beam dilution effect. Lower panel: Same as upper panel but for the case of fixed thermal pressure ($P_{\text{th}}$).}
    \label{fig_2}
\end{figure*}

A schematic diagram illustrating the generation of H{\sc i} emission spectra is shown in Fig.~\ref{fig_1}. An example of H{\sc i} emission-absorption spectra along a line of sight, without and with beam smoothing applied to the emission spectra, is shown in Fig.~\ref{fig_2}. To obtain the beam-smoothed emission spectra, we first convolved the emission cube to a coarser angular resolution, approximately 15 times larger than the absorption beam, corresponding to a physical scale of $\sim$ 0.15 pc. The resultant synthetic $\tau (v)$ and $T_{\text{B}} (v)$ in both cases (without and with beam smoothing of the emission spectra) in different lines of sight are then  subsequently decomposed into multi-Gaussian components for examining the correlation between non-thermal velocity dispersion ($\sigma_{\rm nth,1D}$) and the line-of-sight length scale ($L_{\text{los}}$). In molecular clouds, when the distance to a cloud is known from observational methods such as trigonometric parallax or stellar extinction, the projected angular size on the plane of the sky can be converted into a physical (linear) size. However, in the present case, the distances to individual H{\sc i} clouds are unknown, and multiple gas components may be present within each velocity channel. Consequently, the angular size on the sky cannot be directly converted into a physical cloud size using distance estimates. Nevertheless, assuming that each gas cloud is isothermal, as adopted in our analysis, its line-of-sight depth, $L_{\rm los}$, can be estimated from the observed thermal pressure, $P_{\rm th}$, and H{\sc i} column density by the formula: $L_{\rm los} = N_{\rm H\textsc{I}} T_{\rm k}/P_{\rm th}$.\\

\section{Multi-Gaussian Fitting of Emission-Absorption Spectra}\label{section_4}

The synthetic H{\sc i} emission brightness temperature ($T_{\text{B}} (v)$) and absorption optical-depth ($\tau (v)$) spectra (without and with beam smoothing the emission spectra)  were obtained from the emission and absorption data cubes. Gaussian noise had been added to both the emission and absorption spectra. In emission spectra, we added 0.04 K of random noise and in absorption spectra we inserted a random noise of 0.0006. The choice of these adopted noise values is entirely arbitrary. Gaussian noise was added to the synthetic emission and absorption spectra to simulate observational uncertainties. The adopted noise levels were used to assess the impact of these uncertainties on the spectral fitting procedure and to establish noise-based fitting criteria. The noisy H{\sc i} emission and absorption spectra were then decomposed into multi-Gaussian components using \texttt{GaussPy} module \citep{2015AJ....149..138L}. Using this module, the absorption spectra were first fitted with multi-Gaussian components and subsequently the emission spectra were fitted with the help of the decomposed absorption spectra, particularly with the values of the center velocities and the FWHMs of the absorption components. During the fitting procedure, we set the allowed ranges of the variation of the center velocities and the FWHM by one channel and 10 percent respectively of their respective absorption components. In addition to that, the residual of the emission spectra was fitted with multiple components which are associated with low optical depths and below the detection limit of the absorption spectra. The code estimates H{\sc i} gas cloud properties which are obtained from the emission spectra by fitting the observed emission spectra for every possible line-of-sight (LOS) arrangement, repeating the fitting for three beam-filling factors ($f$), weighting the LOS solutions by their goodness of fit, and averaging the resulting physical properties for $f$ = 0.0, 0.5, and 1.0. In general, if we consider $f_{ij}$ is the covering fraction of the emission from component $i$ by the foreground component $j$ then the resultant brightness temperature toward a particular line-of-sight is:\\

\begin{equation}
T_{\text{B}}(v) =
\sum_{i=1}^{N} T_{\text{s},i}
\left[1-e^{-\tau_{i}(v)}\right]
\prod_{j~\epsilon~{\text{foreground ($i$)}} }^{N}
\left[(1-f_{ij})+f_{ij}~e^{-\tau_j(v)}\right].
\end{equation}

Here, the first term on the right hand side is the emission of a cloud and the second term is the attenuation produced by the foreground clouds. However, if we assume a single factor $f$ as a fraction for each background cloud that is attenuated by the foreground clouds rather than a separate $f_{ij}$ for every foreground-background pair, then the expression can be written more simply as:

\begin{equation}
T_\text{B}(v) =
\underbrace{\sum_{i=1}^{N} (1-f)\,T_{\text{s},i}
\left[1-e^{-\tau_i(v)}\right]}_{\text{Foreground unabsorbed emission}}
~~~+
\underbrace{\sum_{i=1}^{N} f\,T_{\text{s},i}
\left[1-e^{-\tau_i(v)}\right]
e^{-\sum_{j<i}\tau_j(v)}}_{\text{Background emission attenuated by foreground gas}}.
\end{equation}

In the studies of \cite{2003ApJS..145..329H,2003ApJ...586.1067H}, and subsequently in \cite{2014ApJ...793..132S,2018ApJS..238...14M,2019ApJ...880..141N}, a more simplified version was adopted. There the filling factor $f$ was applied only to the emission-detected components rather than to all the components. We followed the same approach in the present study. From our simulated 5 pc region, we selected 80 distinct lines of sight (LOSs), giving slightly higher priority to regions with high H{\sc i} column densities. These regions are expected to contain a larger number of small-scale gas cloud components, making it particularly suitable for investigating the effect of beam dilution. We performed this procedure for two different scenarios: one with variable thermal pressure ($P_\text{th}$) and the other with fixed thermal pressure ($P_\text{th}$).\\

\begin{table*}
\centering
\caption{Correlation between non-thermal velocity dispersion ($\sigma_\text{nth,1D}$) and length scale ($L_\text{los}$) using synthetic H{\sc i} emission-absorption spectra.}
\label{tab:synthetic_hi_linewidth_size}
\begin{tabular}{cccc}
\hline\hline
Property of the data points & No. of components &
\makecell{Fitted power law ($A$ and $\alpha$)\\
$L_{\text{los}} > 0.10~\mathrm{pc}$} & Remarks \\
\hline

\makecell{$P_{\rm th}$ varying and no beam \\
smoothing of emission spectra}
& 138
& $A$ = 1.489$_{-0.016}^{+0.017}$, $\alpha$ = 0.549$_{-0.008}^{+0.008}$
& \makecell{Correlation breaks at smaller \\
length scales due to the\\
 beam resolution.}\\

\hline

\makecell{$P_{\rm th}$ varying and \\
beam-smoothed emission spectra}
& 107
& $A$ = 1.659$_{-0.019}^{+0.021}$, $\alpha$ = 0.376$_{-0.015}^{+0.025}$
& \makecell{Power law becomes shallower \\
compared to the earlier one\\ 
due to the beam \\
smoothing of the emission spectra.}\\ 

\hline

\makecell{$P_{\rm th}$ fixed and no beam \\
smoothing of emission spectra}
& 122
& $A$ = 1.359$_{-0.012}^{+0.012}$, $\alpha$ = 0.540$_{-0.018}^{+0.018}$
&  \makecell{Correlation breaks at smaller \\
length scales due to the\\
 beam resolution.}\\

\hline

\makecell{$P_{\rm th}$ fixed and beam-smoothed \\
emission spectra}
& 109
& $A$ = 1.604$_{-0.035}^{+0.015}$, $\alpha$ = 0.300$_{-0.019}^{+0.011}$
& \makecell{Power law becomes shallower \\
compared to the earlier one\\ 
due to the beam \\
smoothing of the emission spectra.}\\ 

\hline\hline
\end{tabular}
\end{table*}

\begin{figure*}[!ht]
\centering
\includegraphics[width=3.2in,height=2.53in,angle=0]{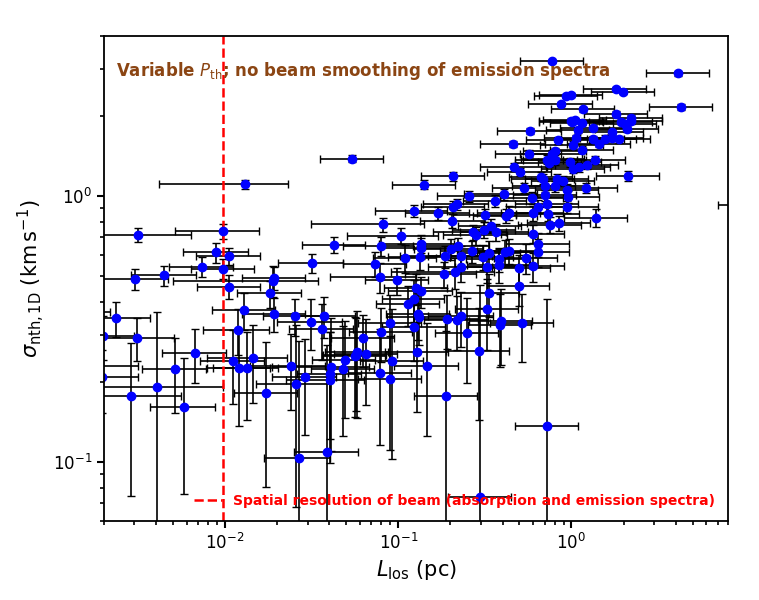}\includegraphics[width=3.2in,height=2.5in,angle=0]{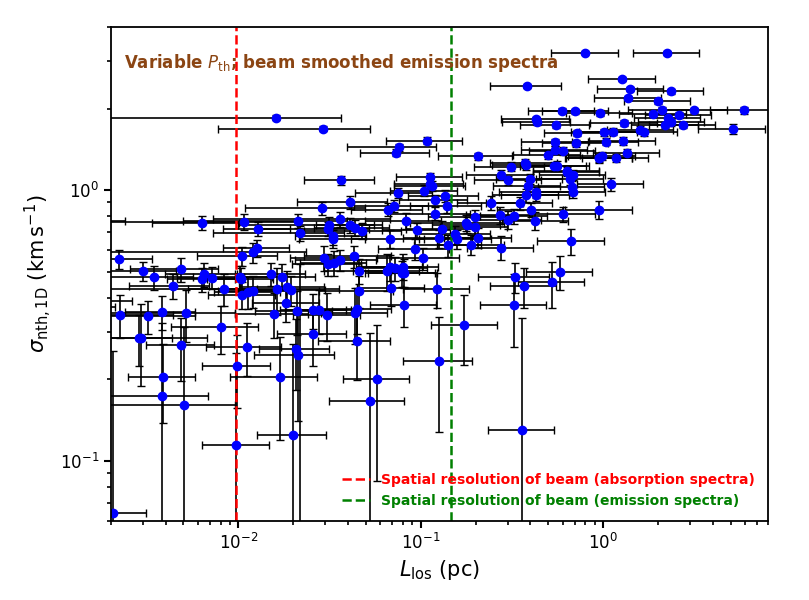}\\
	\caption{Correlation between non-thermal velocity dispersion ($\sigma_\text{nth,1D}$) and length scale ($L_\text{los}$) without and with beam smoothing of the emission spectra when thermal pressure ($P_\text{th}$) varies form 10$^{3.2}$ to 10$^{4.0}$ K cm$^{-3}$. The blue dots represent the synthetic data points, while the associated black solid lines indicate their uncertainties.}
    \label{fig_3}
\end{figure*}

\begin{figure*}[!ht]
\centering
\includegraphics[width=3.2in,height=2.5in,angle=0]{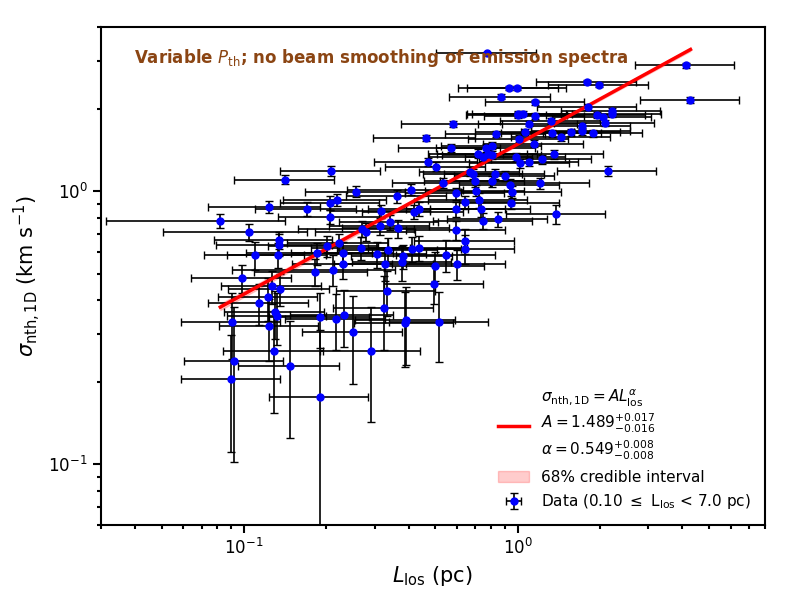}\includegraphics[width=3.2in,height=2.5in,angle=0]{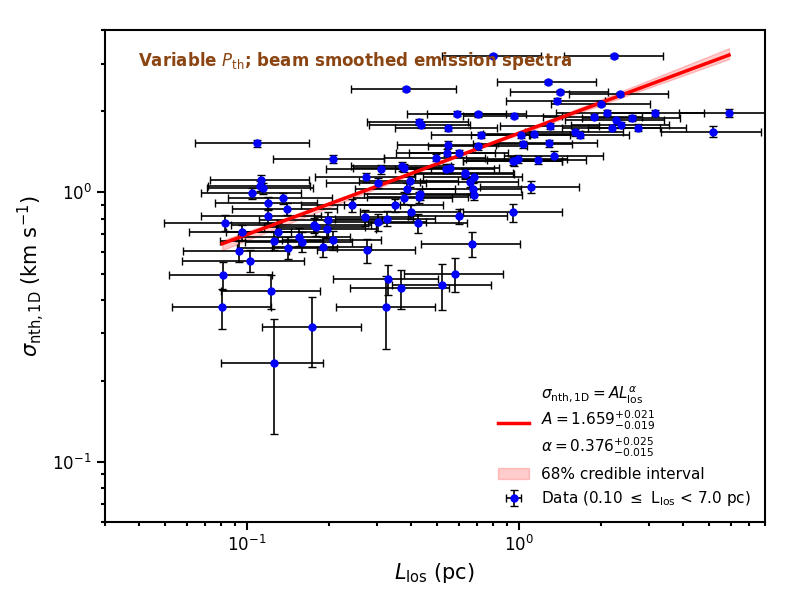}\\
	\caption{Correlation (beyond $\sim$ 0.10 pc) between non-thermal velocity dispersion ($\sigma_\text{nth,1D}$) and length scale ($L_\text{los}$) without and with beam smoothing of the emission spectra when thermal pressure ($P_\text{th}$) varies form 10$^{3.2}$ to 10$^{4.0}$ K cm$^{-3}$. The blue dots represent the synthetic data points, while the associated black solid lines indicate their uncertainties. The red solid line denotes the best-fit relation derived using the MCMC method. For the two scenarios, the best-fit parameters $A$ and $\alpha$ are 1.489, 0.549 and 1.659, 0.376, respectively. These results indicate that beam smoothing of the emission spectra leads to a shallower power-law relation. }
    \label{fig_5}
\end{figure*}

\begin{figure*}[!ht]
\centering
\includegraphics[width=3.2in,height=2.5in,angle=0]{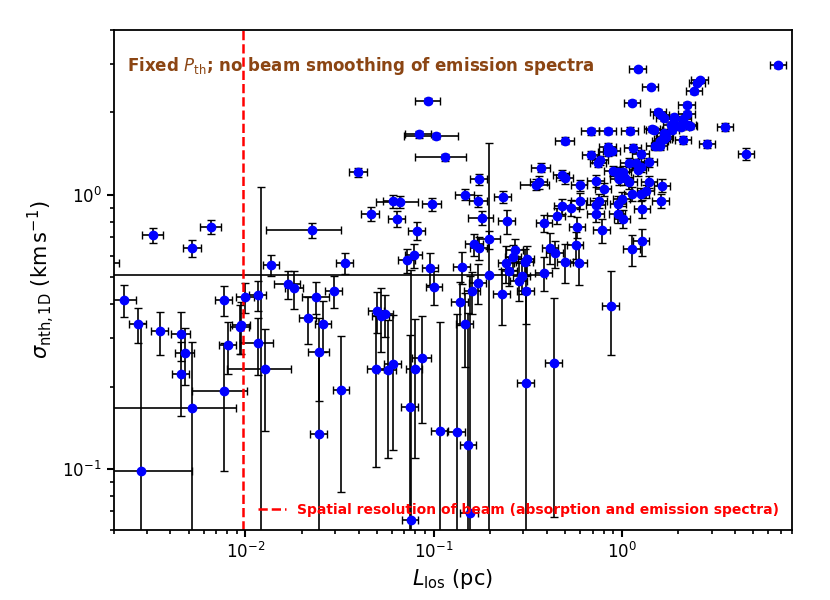}\includegraphics[width=3.2in,height=2.5in,angle=0]{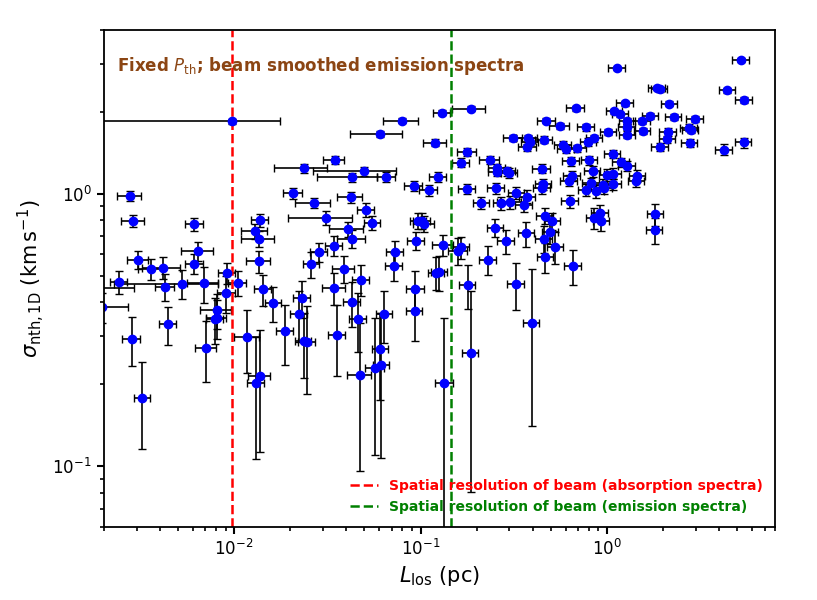}\\
	\caption{Correlation between non-thermal velocity dispersion ($\sigma_\text{nth,1D}$) and length scale ($L_\text{los}$) without and with beam smoothing of the emission spectra when thermal pressure ($P_\text{th}$) is fixed at 3800 K cm$^{-3}$. The synthetic data points are shown as blue dots, with their corresponding uncertainties represented by black solid lines.}
    \label{fig_4}
\end{figure*}

\begin{figure*}[!ht]
\centering
\includegraphics[width=3.2in,height=2.55in,angle=0]{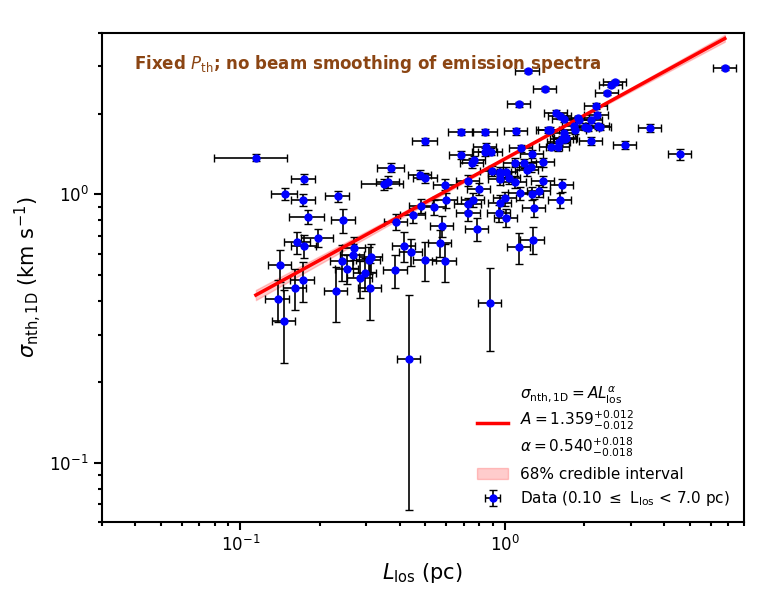}\includegraphics[width=3.2in,height=2.5in,angle=0]{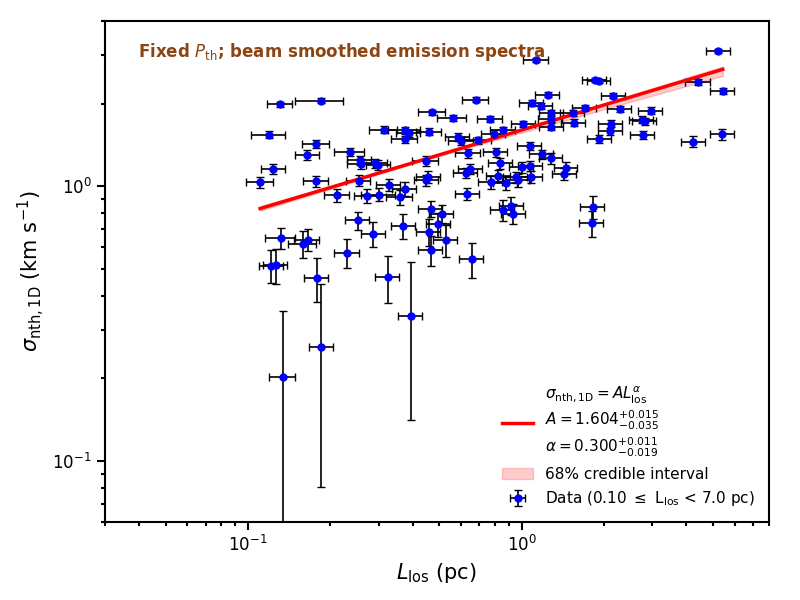}\\
	\caption{Correlation (beyond $\sim$ 0.10 pc) between non-thermal velocity dispersion ($\sigma_\text{nth,1D}$) and length scale ($L_\text{los}$) without and with beam smoothing of the emission spectra when thermal pressure ($P_\text{th}$) is fixed at 3800 K cm$^{-3}$. The blue dots represent the synthetic data points, while the associated black solid lines indicate their uncertainties. The red solid line denotes the best-fit relation derived using the MCMC method. The best fitted parameters $A$ and $\alpha$ for the first scenario (without beam smoothing) are 1.359 and 0.540 and for the second scenario (with beam smoothing) are 1.604 and 0.300 respectively. Results indicates that  power law becomes shallower due to the beam smoothing of the emission spectra. }
    \label{fig_6}
\end{figure*}

\begin{figure*}[!ht]
\centering
\includegraphics[width=3.2in,height=2.62in,angle=0]{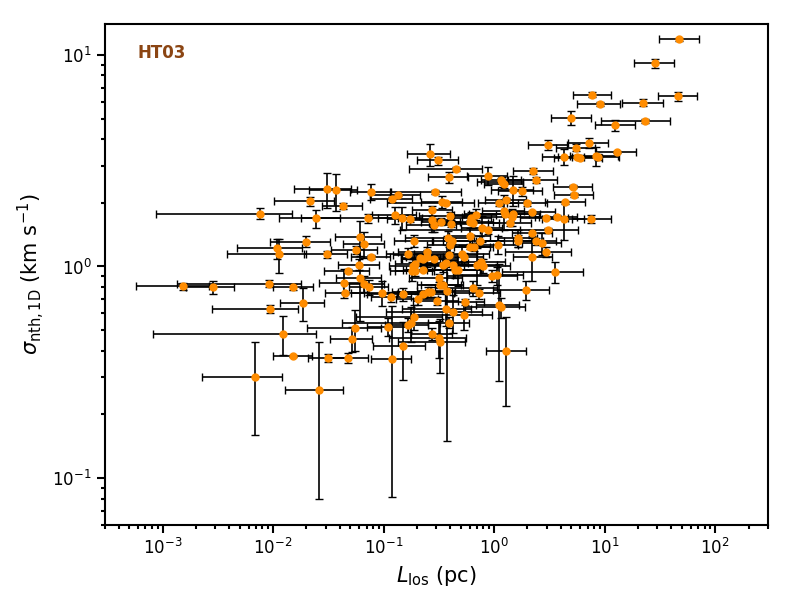}\includegraphics[width=3.2in,height=2.62in,angle=0]{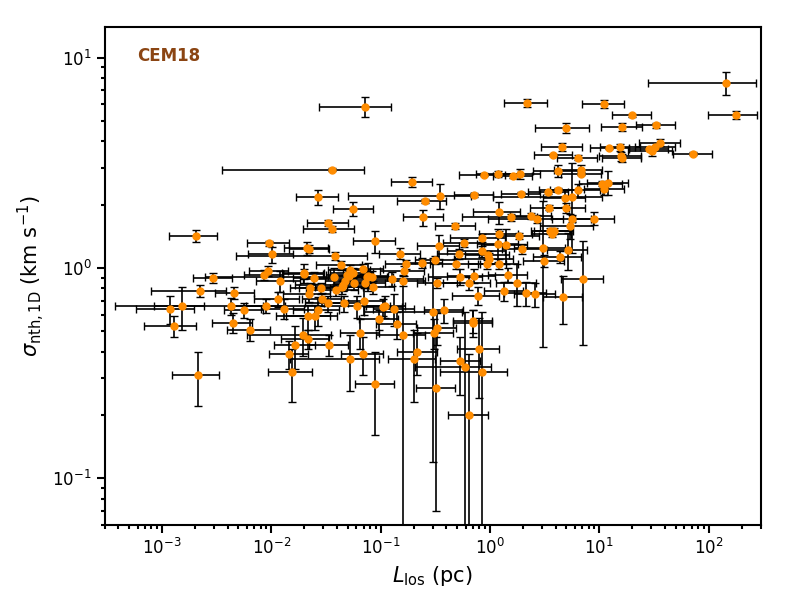}\\
\includegraphics[width=3.2in,height=2.62in,angle=0]{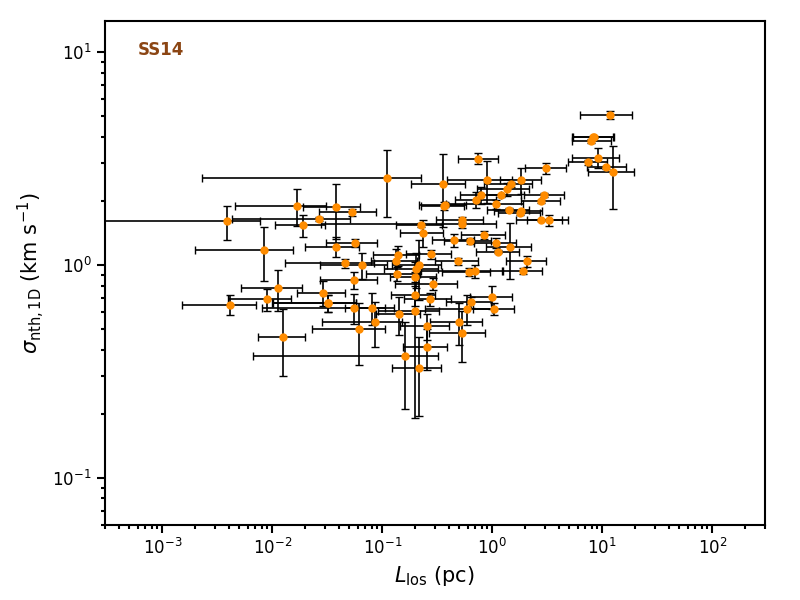}\includegraphics[width=3.2in,height=2.62in,angle=0]{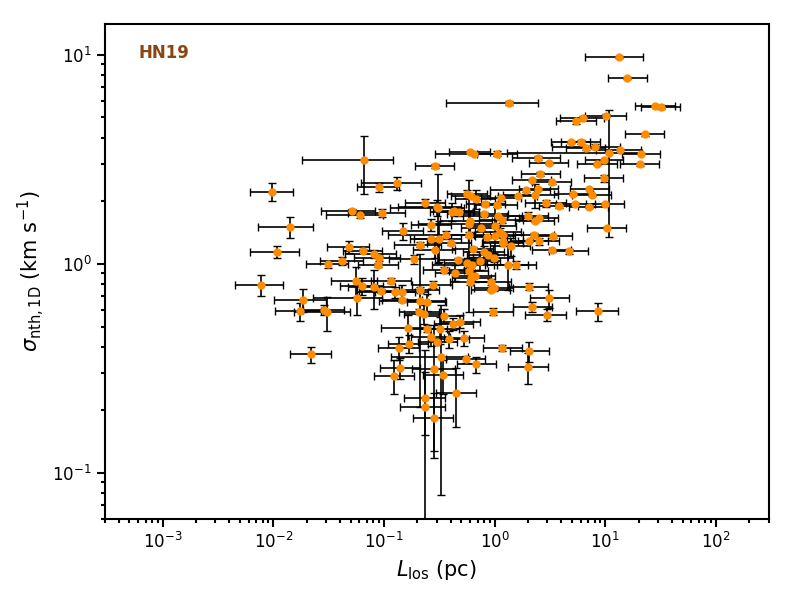}\\
	\caption{Observed Correlation between non-thermal velocity dispersion ($\sigma_\text{nth,1D}$) and length scale ($L_\text{los}$) obtained from \texttt{CEM18}, \texttt{HT03}, \texttt{SS14}, and \texttt{HN19} surveys. Here the orange dot points represent the observed data points and the associated black solid lines denote the associated errors. }
    \label{fig_7}
\end{figure*}

\section{Correlation between Non-thermal Velocity Dispersion and Length Scale}\label{section_5}

We obtained the physical properties of individual H{\sc i} gas components from multi-Gaussian fitting of the H{\sc i} emission–absorption spectra. The fitted parameters include the full width at half maximum ($\Delta v_{\rm FWHM}$), peak optical depth ($\tau_{\rm peak}$), spin temperature ($T_{\rm s}$), and central velocity ($v_{\rm c}$). We subsequently estimated the kinetic temperature ($T_{\rm k}$) from the spin temperature using the numerical calculations presented by \cite{2001A&A...371..698L}.\\

Using these derived parameters, we first calculated the non-thermal velocity dispersion ($\sigma_{\rm nth,1D}$) by subtracting the thermal contribution ($\sigma_{\rm th,1D}$) from the total velocity dispersion ($\sigma_{\rm tot,1D}$), following\\

\begin{equation}\label{eqn_1}
\sigma_{\rm nth,1D} =
\sqrt{\sigma_{\rm tot,1D}^{2} -
\sigma_{\rm th,1D}^{2}}~.
\end{equation}

Here, the thermal velocity dispersion is given by $\sigma_{\rm th,1D} = \sqrt{k_{\rm B}T_{\rm k}/m_{\rm H}}$, where $k_{\rm B}$ is the Boltzmann constant and $m_{\rm H}$ is the mass of a hydrogen atom.\\

To estimate the characteristic length scale ($L_\text{los}$) of each H{\sc i} component, we first calculated its column density using\\

\begin{equation}
N({\text{H\sc i}}) =
1.823 \times 10^{18}\sqrt{2\pi}\,
T_{\rm s}\,\tau_{\rm peak}\,
\sigma_{\rm tot,1D}~{\rm cm}^{-2},
\end{equation}

where $\sigma_{\rm tot,1D}$ is expressed in km s$^{-1}$. We then estimated the characteristic length scale using the thermal pressure ($P_{\rm th}$), assuming thermal pressure equilibrium:\\

\begin{equation}\label{eqn_2}
L_\text{los} = \frac{N({\text{H\sc i}})T_{\rm k}}{P_{\rm th}}~.
\end{equation}

Finally, we propagated the uncertainties in the derived quantities to estimate the uncertainties in the non-thermal velocity dispersion and characteristic length scale. The corresponding expressions are \citep{2023PASA...40...46K}:\\

\begin{equation}\label{eqn_3}
\Delta \sigma_{\rm nth,1D} =
\frac{
\sqrt{
4~\sigma_{\rm tot,1D}^{2}
(\Delta\sigma_{\rm tot,1D})^{2}
+
(\Delta T_{\rm k})^{2}/a^{2}
}
}{
2\sqrt{
\sigma_{\rm tot,1D}^{2}-T_{\rm k}/a
}
},
\end{equation}

where $a=m_{\rm H}/k_{\rm B}$, with the appropriate unit conversion when velocities are expressed in km s$^{-1}$.\\

The uncertainty in the characteristic length scale is given by \citep{2023PASA...40...46K}\\

\begin{equation}
\label{eqn_4}
\Delta L_\text{los} = L_\text{los}~\bigg[\left(\frac{\Delta T_{\rm s}}{T_{\rm s}} + \frac{\Delta T_{\rm k}}{T_{\rm k}}\right)^2 + \left(\frac{\Delta\tau_{\rm peak}}{\tau_{\rm peak}}\right)^2 + \left(\frac{\Delta\sigma_{\rm tot,1D}}{\sigma_{\rm tot,1D}}\right)^2 + \left(\frac{\Delta P_{\rm th}}{P_{\rm th}}\right)^2\bigg]^{1/2}.
\end{equation}\\

The uncertainty in the spin temperature ($T_{\rm s}$) was estimated following the weighted uncertainty prescription of \cite{2003ApJS..145..329H,2003ApJ...586.1067H}. It accounts for two contributions: (1) the scatter in $T_{\rm s}$ among different line-of-sight (LOS) orderings and (2) the formal fitting uncertainties associated with individual fits. These two contributions were combined in quadrature, using weights proportional to the inverse residual variance of each fit.
Following the uncertainty estimation for $T_{\rm s}$, we calculated the uncertainty in $T_{\rm k}$, accounting for the correlation between the two uncertainties, which are therefore not independent. On the other hand, the uncertainties in the fitted spectral parameters, including the peak optical depth ($\tau_{\rm peak}$) and the total velocity dispersion ($\sigma_{\rm tot,1D}$), were obtained directly from the spectral fitting. And lastly, for the thermal pressure ($P_{\rm th}$), we adopted asymmetric uncertainties of $+1820$ and $-1220$ K cm$^{-3}$ at the $1\sigma$ level from the observational work of \cite{2011ApJ...734...65J}. After calculating $\sigma_{\text{nth,1D}}$ and $L_\text{los}$, we investigated the correlation between these two quantities.\\

For the case in which $P_{\text{th}}$ varies between $10^{3.2}$ and $10^{4.0}$ K cm$^{-3}$, we considered two different scenarios. In the first scenario, the emission and absorption spectra were analyzed at the same native spatial resolution of $\sim 0.01$ pc. In the second scenario, the emission spectra were first smoothed to a coarser spatial resolution of $\sim 0.15$ pc, approximately 15 times coarser than the spatial resolution of the absorption spectra, before examining the correlation. The resulting samples contain 204 and 205 components for the first and second scenarios, respectively. We show the correlation between $\sigma_{\rm tot,1D}$ and $L_\text{los}$ for the two scenarios in Fig.~\ref{fig_3}. From visual inspection, we notice that the correlation begins to break down at smaller length scales, approaching the native spatial resolution of the telescope. Although the exact length scale at which this occurs is difficult to determine, it appears to be close to the telescope's spatial resolution. We also notice that the correlation appears to become shallower when the emission spectra are smoothed to a coarser spatial resolution. To quantify this effect, we examined the correlation in both scenarios by fitting the data points with $L_\text{los} > 0.10$ pc. The choice of this length scale is entirely arbitrary. Although it is close to the spatial resolution, determining the exact scale is difficult. Using the Markov chain Monte Carlo (MCMC) method, we obtained the best-fit parameters $A$ and $\alpha$ of the power-law relation. For the first scenario (native spatial resolution), we obtained $A = 1.489_{-0.016}^{+0.017}$ and $\alpha = 0.549_{-0.008}^{+0.008}$, whereas for the second scenario (smoothed emission spectra), we obtained $A = 1.659_{-0.019}^{+0.021}$ and $\alpha = 0.376_{-0.015}^{+0.025}$. These results are presented in Table \ref{tab:synthetic_hi_linewidth_size} and shown in Fig. \ref{fig_5}, while the details of the MCMC methodology are discussed in Appendix \ref{Appendix_F}. From these results it is confirmed that the power-law relation becomes shallower when the emission spectra are smoothed to a coarser spatial resolution.\\ 

For the other case, in which $P_{\text{th}}$ is fixed at its median value of 3800 K cm$^{-3}$, we also considered two similar scenarios: (i) emission and absorption spectra at the same native spatial resolution, and (ii) emission spectra smoothed to a coarser spatial resolution. The resulting samples contain 196 and 196 components for the first and second scenarios, respectively. Figure~\ref{fig_4} shows the correlation between $\sigma_{\rm tot,1D}$ and $L_{\rm los}$ for the two scenarios. Here, we also observe that the correlation begins to break down at smaller length scales, approaching the beam resolution. Furthermore, the correlation appears to become shallower when the emission spectra are smoothed to a coarser spatial resolution. The best-fit parameters, $A$ and $\alpha$, of the power-law relation for $L_\text{los}$ are $A = 1.359_{-0.012}^{+0.012}$ and $\alpha = 0.540_{-0.018}^{+0.018}$ for the first scenario, and $A = 1.604_{-0.035}^{+0.015}$ and $\alpha = 0.300_{-0.019}^{+0.011}$ for the second scenario, in which the emission spectra are smoothed to a coarser spatial resolution. The results are summarized in Table \ref{tab:synthetic_hi_linewidth_size} and illustrated in Fig. \ref{fig_6}, with the details of the MCMC methodology provided in Appendix \ref{Appendix_F}.\\

\section{Comparison with Observational Results}\label{section_6}

We now compare the correlations obtained from our synthetic data with those derived from observations. For that, we have taken the fitted parameters from the large scale surveys \citep{2003ApJS..145..329H,2003ApJ...586.1067H} and the earlier works of \cite{2014ApJ...793..132S} and \cite{2019ApJ...880..141N}. From the fitted parameters we have calculated the $\sigma_\text{nth,1D}$ and $L_\text{los}$ and their associated errors using the Eqns. \ref{eqn_1}, \ref{eqn_2}, \ref{eqn_3}, and \ref{eqn_4}. We have also observed the similar effects that at the lower scales there is no as such correlation observed as obtained synthetic correlation. These results are presented in Fig. \ref{fig_7}. Determining the exact characteristic length scale ($L_\text{los}$) below which the correlation appears to break is extremely challenging. Nevertheless, a similar behavior has been reported in several previous observational studies. In these observations, the linewidth–size correlation appears to break down below a characteristic scale ($L_\text{los}$) of approximately 0.40 pc \citep{2023PASA...40...46K}, which is considerably larger than the corresponding scale of $\sim 0.10$ pc obtained from our simulations. We emphasize that our synthetic spectra are generated using a simplified toy model of the neutral ISM. Therefore, an exact correspondence between the characteristic length scales inferred from observations and those obtained from numerical simulations is not necessarily expected. However, the overall behavior, which is the primary focus of our study, is remarkably similar. This agreement provides a useful opportunity to investigate the underlying physical reasons for the breakdown of the power-law correlation at smaller length scales.\\

\section{Discussion}\label{section_7}

\begin{figure}[htbp]
    \centering

    \begin{tikzpicture}[
        node distance=0.65cm,
        block/.style={
            rectangle,
            rounded corners=3pt,
            draw=blue!60!black,
            fill=blue!5,
            thick,
            text width=8cm,
            minimum height=0.85cm,
            align=center,
            font=\small,
            inner sep=8pt
        },
        arrow/.style={
            -{Stealth[length=3mm]},
            thick,
            draw=black!75
        }
    ]

    \node[block] (step1)
    {\textbf{Step 1:} Generation of turbulent velocity field};

    \node[block, below=of step1] (step2)
    {\textbf{Step 2:} Generation of density and kinetic temperature fields};

    \node[block, below=of step2] (step3)
    {\textbf{Step 3:} Conversation of kinetic temperature to spin temperature};

    \node[block, below=of step3] (step4)
    {\textbf{Step 4:} Modelling of H{\sc i} radiative transfer};

    \node[block, below=of step4] (step5)
    {\textbf{Step 5:} Generation of synthetic H{\sc i} emission and absorption spectra};

    \node[block, below=of step5] (step6)
    {\textbf{Step 6:} Multi-Gaussian fitting of H{\sc i}  emission and absorption spectra};

    \node[block, below=of step6] (step7)
    {\textbf{Step 7:} Examination of the effect of spatial resolution, spectral blending, beam dilution, and thermal pressure on the H{\sc i} linewidth--size correlation};

    \node[block, below=of step7] (step8)
    {\textbf{Step 8:} Comparison with observations};

    \draw[arrow] (step1) -- (step2);
    \draw[arrow] (step2) -- (step3);
    \draw[arrow] (step3) -- (step4);
    \draw[arrow] (step4) -- (step5);
    \draw[arrow] (step5) -- (step6);
    \draw[arrow] (step6) -- (step7);
    \draw[arrow] (step7) -- (step8);

    \end{tikzpicture}

    \caption{Schematic flowchart of the simulation and analysis pipeline. 
    The workflow includes generating velocity, density, and kinetic 
    temperature fields; converting kinetic temperature to spin temperature; 
    performing H\,{\sc i} radiative transfer to produce synthetic emission and 
    absorption spectra; applying multi-Gaussian fitting to the synthetic 
    spectra; examining the linewidth--size correlation at different beam sizes; 
    and comparing the results with observations.}

    \label{fig:simulation_pipeline}

\end{figure}
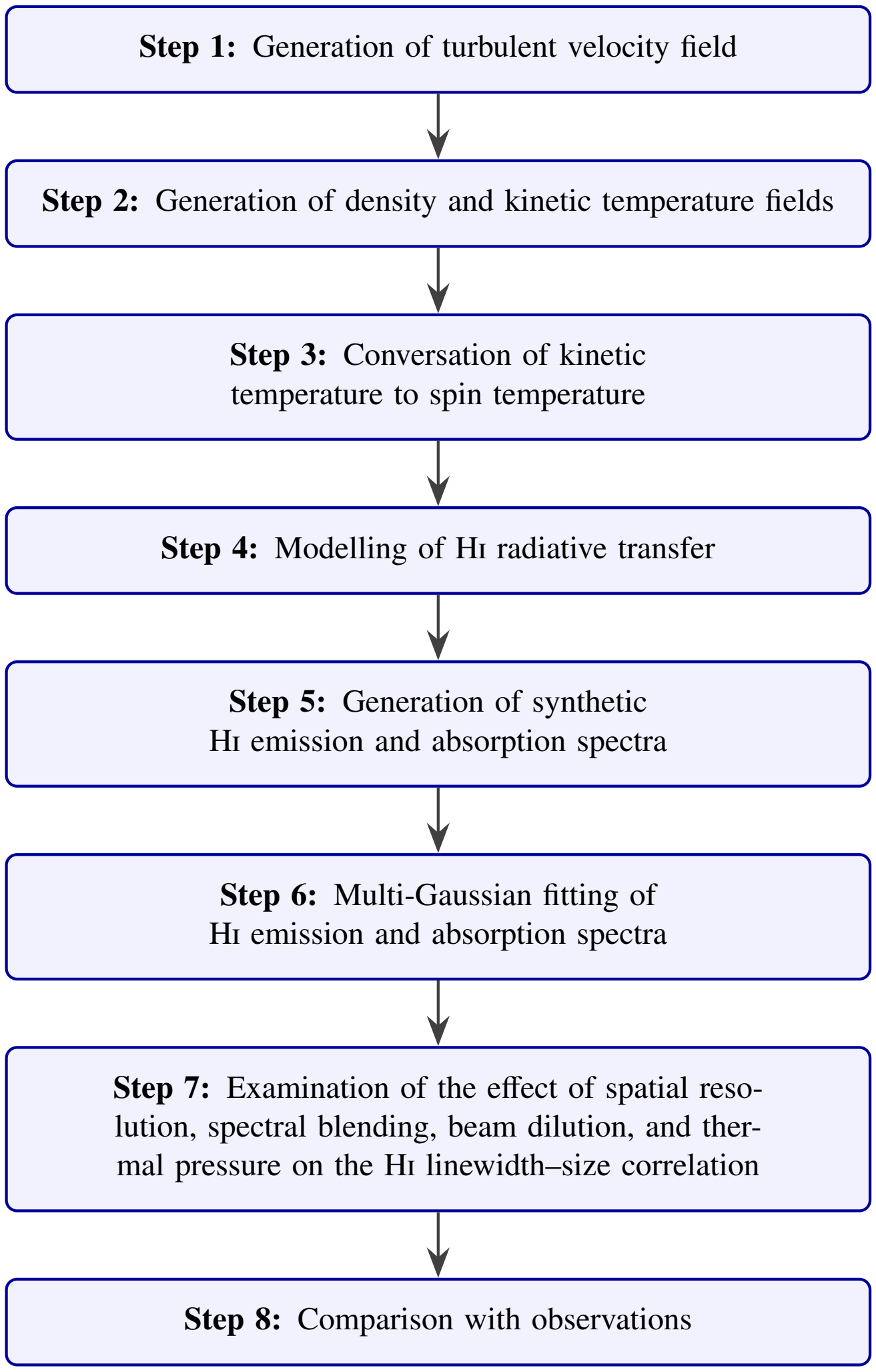

We have examined the non-thermal velocity dispersion ($\sigma_\text{nth,1D}$) and the length scale ($L_\text{los}$) in neutral ISM using the synthetic H{\sc i} emission-absorption spectra and then compared with observational results. For generating the synthetic spectra, we first generated the turbulent velocity field and subsequently density and temperature fields. From that velocity, density and temperature fields with the help of detailed radiative transfer modeling we generated the synthetic H{\sc i} emission-absorption spectra. The schematic flowchart of these steps are shown in Fig. \ref{fig:simulation_pipeline}. After generating the synthetic H{\sc i} emission–absorption spectra, we decomposed them into multiple Gaussian components using the \texttt{GaussPy} module \citep{2015AJ....149..138L}. The primary motivation was to investigate the effects of beam dilution, spatial resolution, spectral blending, and thermal pressure on the correlation between $\sigma_\text{nth,1D}$ and $L_\text{los}$. We considered two thermal pressure configurations in the simulated region: (i) variable thermal pressure and (ii) fixed thermal pressure. For each configuration, we generated synthetic spectra under two different observational scenarios: (a) both emission and absorption spectra were obtained at their native spatial resolution ($\sim 0.01$ pc), and (b) the emission spectra were first smoothed to a coarser spatial resolution ($\sim 0.15$ pc), while retaining the native resolution for the absorption spectra. The results for the different thermal pressure configurations and spatial resolution scenarios are presented in Figs. \ref{fig_3}, \ref{fig_5}, \ref{fig_4}, \ref{fig_6}.

\subsection{Effect of thermal pressure}

As mentioned earlier, we performed the analysis considering two thermal pressure configurations: (a) variable thermal pressure and (b) fixed thermal pressure. Interestingly, both configurations yield very similar values of the power-law normalization ($A$) and index ($\alpha$). This suggests that, provided the column-density-weighted thermal pressure distribution follows the observationally inferred pressure range of $10^{3.2}$–$10^{4.0}$ K cm$^{-3}$, with a median value of 3800 K cm$^{-3}$, the resulting $\sigma_\text{nth,1D}$–$L_\text{los}$ correlation is not significantly affected by variations in thermal pressure.\\

\subsection{Effects of spatial resolution and spectral line decomposition}

The observed departure from the linewidth–size correlation occurs at the smallest spatial scales probed in each configuration. Notably, this departure is already present in our synthetic observations, although we have not introduced any additional subgrid turbulent broadening to account for unresolved velocity fluctuations within individual computational cells. We attribute this departure primarily to line-of-sight confusion, intensity weighting, and spectral blending. Spatial variations in H{\sc i} density causes different regions along the line of sight to contribute unequally to the observed emission-weighted velocity distribution. Furthermore, physically distinct structures at different distances along the line of sight may overlap in velocity space and contribute to the same spectral feature, making it difficult for multi-Gaussian decomposition to uniquely recover their individual velocity dispersions. The relative importance of these effects is expected to increase gradually towards smaller spatial scales, where the intrinsic turbulent linewidth decreases. Consequently, they can introduce additional scatter in the measured non-thermal velocity dispersion and contribute to the observed flattening of the linewidth–size relation. We note that unresolved turbulent motions within individual computational cells could provide an significant additional contribution to the non-thermal linewidth at small scales. However, estimating this contribution requires a physically justified prescription for the unresolved internal velocity dispersion; the velocity differences between neighboring cells do not necessarily provide a direct measure of this quantity. In the absence of a reliable prescription, we do not introduce an additional subgrid turbulent broadening term. Therefore, the unresolved turbulent contribution, if significant, could further increase the measured non-thermal linewidth at small scales and potentially enhance the observed flattening. In contrast, the sub-cube analysis discussed in Appendix \ref{Appendix_1} directly calculates the velocity dispersion from the spatially correlated computational-cell velocities, without the intensity-weighted superposition and spectral blending involved in constructing and decomposing the synthetic emission spectra. As a result, the expected linewidth–size scaling is largely preserved down to scales close to the numerical resolution limit.\\

\subsection{Effect of beam dilution}

\begin{figure*}[!ht]
\centering
\includegraphics[width=3.3in,height=2.4in,angle=0]{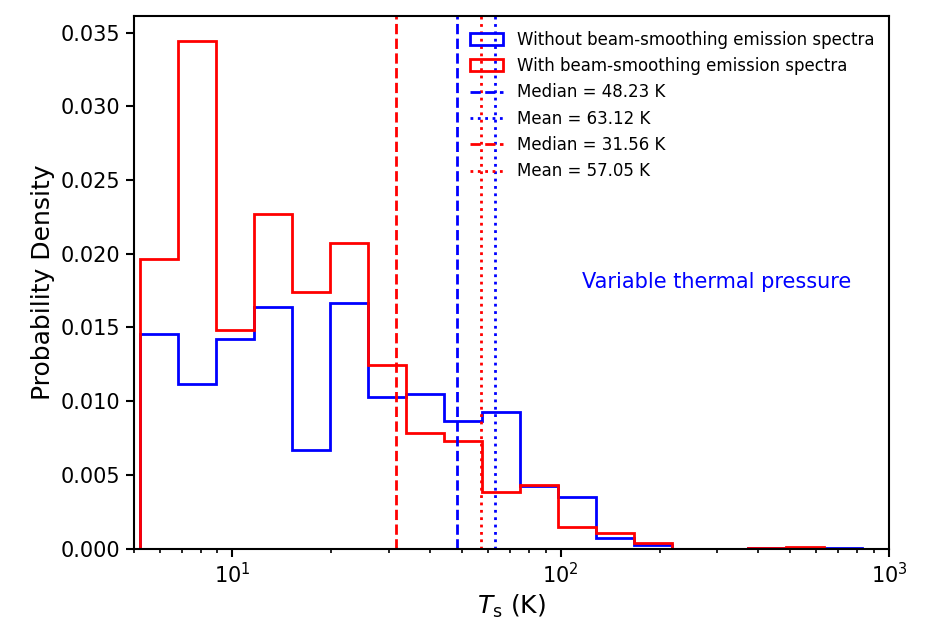}~~~~~~~~~\includegraphics[width=3.3in,height=2.4in,angle=0]{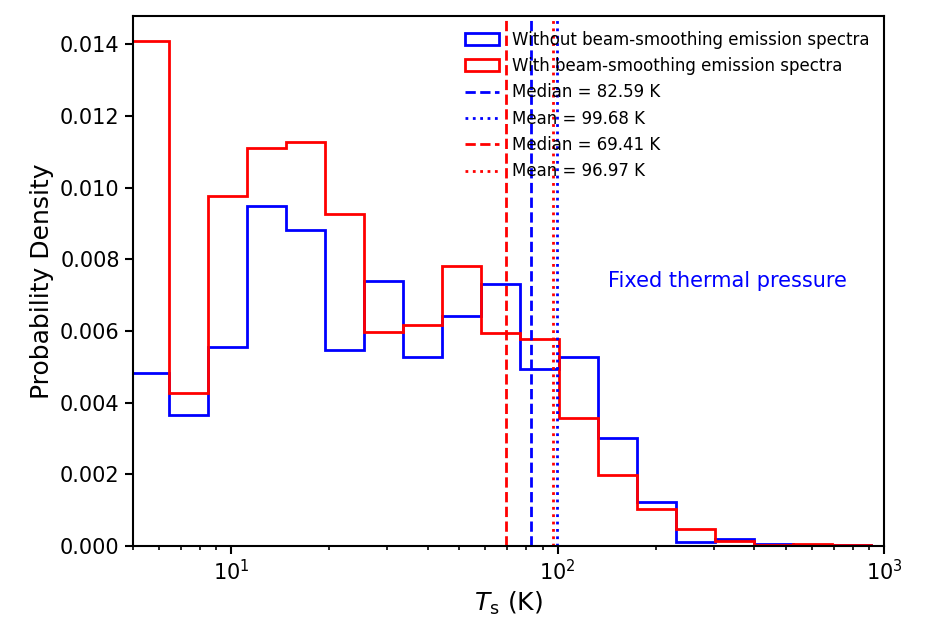}\\
	\caption{Left: Distribution of the spin temperature ($T_\text{s}$) for the variable thermal pressure case, comparing the two scenarios with and without beam smoothing of the emission spectra. Beam smoothing leads to an underestimation of $T_\text{s}$. Right: Same as the left panel, but for the fixed thermal pressure case.}
    \label{fig_100}
\end{figure*}

Another effect called beam dilution has a significant impact on the $\sigma_\text{nth,1D}$–$L_\text{los}$ correlation. As shown in Figs. \ref{fig_3}, \ref{fig_5}, \ref{fig_4} and \ref{fig_6}, for both variable and fixed thermal pressure configurations, the power-law relation becomes shallower when the emission data are smoothed to a coarser spatial resolution. To quantify this effect, we fitted power laws to the correlations obtained before and after smoothing the emission data. We find that smoothing reduces the power-law index $\alpha$ from 0.55 to 0.38 in the variable thermal pressure scenario and from 0.54 to 0.30 in the fixed thermal pressure scenario. This can be attributed to the beam dilution of small gas structures whose spatial extents are smaller than the smoothed emission beam ($\sim 0.15$ pc). These structures are significantly diluted by the coarser beam, resulting in a reduction in their peak brightness temperatures. Consequently, the spin temperature ($T_\text{s}$) is underestimated, leading to an overestimation of $\sigma_\text{nth,1D}$. The spin temperature distributions ($T_{\rm s}$) for the variable and fixed thermal pressure cases, both with and without beam smoothing of the emission spectra, are shown in Fig. \ref{fig_100}. The histograms reveal a systematic decrease in the median spin temperature following beam smoothing in both cases. For the variable thermal pressure case, the median $T_{\rm s}$ decreases from 48.23 K to 31.56 K, whereas for the fixed thermal pressure case, it decreases from 82.59 K to 69.41 K. These results indicate that beam dilution leads to an underestimation of the spin temperature relative to its value obtained from the unsmoothed emission spectra.\\

This systematically alters the $\sigma_\text{nth,1D}$–$L_\text{los}$ correlation, resulting in a shallower power-law slope compared to the case in which the emission spectra are retained at their native spatial resolution. Although the simulated results primarily show a flattening of the linewidth–size power law due to beam dilution, the properties of small-scale gas clouds may introduce additional effects. In particular, even with sufficiently high spatial resolution, substantial beam dilution associated with the intrinsic properties of small-scale clouds may lead to an overestimation of the non-thermal velocity dispersion, potentially affecting the linewidth–size relation at smaller scales. Therefore, even at extremely high spatial resolution, severe beam dilution arising from the intrinsic properties of small-scale gas clouds may lead to an overestimation of the non-thermal velocity dispersion, potentially causing a breakdown of the linewidth–size power-law relation at small scales.\\


\subsection{Observational studies using H{\sc i} spectral line}

A similar behavior may also affect the $\sigma_\text{nth,1D}$–$L_\text{los}$ correlations obtained in previous observational H{\sc i} emission–absorption studies \citep{2008MNRAS.387L..18R,2023PASA...40...46K}, where these quantities were derived using the fitted parameters of Gaussian-decomposed spectral components and the observed thermal pressure distribution. The results are presented in Fig. \ref{fig_7}. In these studies the correlation starts to break near about 0.4 pc \citep{2023PASA...40...46K}.  In these studies, the absorption spectra were obtained towards background quasars, providing high angular resolution, typically ranging from few milli-arcseconds to a few arcseconds. In contrast, the emission spectra were primarily obtained using the Arecibo single-dish telescope, which has a beam size of $\sim 3$ arcmin at the H{\sc i} 21-cm rest frequency. This corresponds to physical scales of approximately 0.44 pc at a distance of 0.50 kpc and 0.87 pc at a distance of 1.0 kpc. Consequently, small-scale cloud structures with sizes below these physical scales remain spatially unresolved in emission. For such structures, the beam filling factor ($f_\text{beam}$) is less than unity, resulting in a reduction in the observed brightness temperature while leaving the observed line width approximately unchanged. The observed brightness temperature can therefore be expressed as
\begin{equation}
T_{\rm B,obs} = f_{\rm beam} T_{\rm B,true}.
\end{equation}

For example, for a beam filling factor of $f_\text{beam}=0.2$ and an intrinsic brightness temperature of $T_{\rm B,true}=23$ K, the observed brightness temperature decreases to $T_{\rm B,obs}=4.6$ K. Interestingly, \cite{2023PASA...40...46K} reported median observed brightness temperatures of $\sim 23$ K for CNM components with $L_\text{los}>0.4$ pc, compared to $\sim 4$ K for those with $L_\text{los}<0.4$ pc. This difference suggests that beam dilution could plausibly contribute to the systematically lower brightness temperatures observed for smaller CNM components. The existence of such small CNM gas clouds ranging from sub-parsec to AU sizes has been reported in previous studies, and their physical properties remain an active area of investigation \citep{2005ApJ...631..371S, 2005A&A...436L..53B,2010ApJ...722..395B}. Another important consideration is that turbulent structures smaller than the spatial extent of the background quasars remain unresolved. The angular sizes of background quasars can range from a few milli-arcseconds for compact radio cores to several arcseconds for sources with extended radio structures, such as jets and lobes (e.g., \cite{1999A&A...342..378G}). However, their internal structures are generally not spatially resolved in H{\sc i} absorption observations. Consequently, the absorption spectra represent the integrated absorption over the angular extent of the background continuum source, rather than spatially resolved measurements of the intervening H{\sc i} gas. For example, considering a compact background source with an angular size of approximately 20 mas, the corresponding transverse scale at a foreground H{\sc i} cloud distance of 7 kpc is about 6.8$\times$10$^{-4}$ pc or 140 AU. Consequently, the turbulence statistics are also limited by the spatial resolution, potentially causing the power-law scaling to break down at smaller scales. Another important consideration is the spectral blending of narrow velocity components, which can complicate the identification and separation of individual gas structures through multi-Gaussian decomposition of the line-of-sight velocity profiles. Thus, in H{\sc i} emission-absorption observational studies, limited spatial resolution, beam dilution and spectral blending of the multi-Gaussian components can significantly affect the measured linewidth–size relation, leading to a shallower power-law slope and an apparent breakdown of the turbulent scaling at small scales.\\

\cite{2023PASA...40...46K} investigated in detail the properties of small gas cloud components that do not exhibit any correlation. These clouds are distributed throughout the Milky Way Galaxy and, based on the earlier studies of \cite{2010ApJ...722..395B} and \cite{begum2010galacticsmallscalestructure}, they argued that these components exhibit similar physical properties. \cite{2010ApJ...722..395B} and \cite{begum2010galacticsmallscalestructure} suggested that the small, cold gas components may either be characterized by a low thermal pressure of $<100$~K~cm$^{-3}$, possibly arising from the expansion of superbubbles, or by a thermal pressure of $\sim 3000$~K~cm$^{-3}$, potentially resulting from stellar expansion, stellar radiation, and related processes. In contrast, \cite{2011ApJ...734...65J} found that the density-weighted thermal pressure distribution of the cold neutral medium (CNM) follows a log-normal profile, spanning $10^{3.2}$--$10^{4.0}$~K~cm$^{-3}$ with a median value of $\sim 3800$~K~cm$^{-3}$. This suggests that most of the high-column-density gas resides near the median pressure, whereas low-column-density gas may be associated with either the low- or high-pressure tails of the distribution. A similar thermal pressure distribution has also been observed in nearby external galaxies, as reported by \cite{2017ApJ...835..201H}. These findings of thermal pressure profile suggest that thermal pressure variations are less likely to be the primary cause of the breakdown of the power-law scaling at small length scales. This interpretation is further supported by our current study, in which variations in thermal pressure do not produce any noticeable impact on the synthetic linewidth--size correlation.\\

Furthermore, observational results discussed above suggest that the linewidth--size correlation begins to break down at scales of approximately 0.4 pc. However, several previous high-resolution observations have demonstrated that the intensity and velocity power spectra can follow power-law distributions down to scales significantly smaller than 0.4 pc. For example, \cite{2010MNRAS.404L..45R} investigated the opacity fluctuations of H{\sc i} towards Cassiopeia A using the upgraded Giant Metrewave Radio Telescope (uGMRT) and reported a single power-law behavior over scales of 0.07--2.3 pc for the gas in the Perseus spiral arm and 0.002--0.07 pc for the gas in the local arm. Likewise, \cite{2012ApJ...749..144R} investigated small-scale H{\sc i} opacity fluctuations towards 3C 138 using observations obtained with the Karl G. Jansky Very Large Array (VLA), Multi-Element Radio Linked Interferometer Network (MERLIN), and the Very Long Baseline Array (VLBA). They reported a well-constrained power-law behavior over scales of 5--100 AU, suggesting that turbulent fragmentation can extend down to these very small scales. This indicates that the density structures associated with turbulence may persist to much smaller scales than those probed by conventional linewidth--size studies, potentially implying a corresponding velocity correlation at similarly small scales. Likewise, \cite{2024A&A...690L...5P} reported a single power-law behavior in the intensity power spectrum over scales ranging from 10 pc to 20 mpc in the NGC 1333 star-forming region. Using a combined analysis of $^{13}$CO (1--0), C$^{18}$O (3--2), H$^{13}$CO$^{+}$ (1--0), and HNC (1--0) observations, they found no evidence for turbulence dissipation down to the smallest scale probed (20 mpc). This suggests that the dissipation scale of turbulence may lie well below the spatial scales examined in their study and turbulence should follow a power law up to that scale.\\

\section{Conclusions}\label{section_8}
We have investigated the correlation between the non-thermal velocity dispersion ($\sigma_\text{nth,1D}$) and the line-of-sight length scale ($L_\text{los}$) using synthetic H{\sc i} emission–absorption spectra. Our results demonstrate that the correlation can break down at smaller spatial scales owing to the spectral line decomposition of the absorption and or emission spectra, spatial resolution of the absorption spectra and beam dilution of the emission spectra. Furthermore, beam dilution can make the power-law relation shallower when the emission spectra are obtained at a coarser angular resolution than the absorption spectra. These combined effects may also be present in existing Galactic H{\sc i} emission–absorption studies, where absorption spectra are obtained towards background quasars, whereas emission spectra are generally measured towards nearby lines of sight with substantially coarser angular resolution. In the future, high-sensitivity, high-angular-resolution facilities such as SKA-MID and the ngVLA may help mitigate these limitations, particularly beam-dilution effects, by providing H{\sc i} emission and absorption measurements at comparable spatial resolutions. Although higher angular resolution cannot eliminate spectral blending between physically distinct structures along the line of sight, it can reduce spatial averaging and improve the identification of individual structures. This would allow us to investigate the $\sigma_\text{nth,1D}$–$L_\text{los}$ correlation over a wider range of spatial scales and potentially extend it towards the turbulent dissipation scale, provided that sufficient sensitivity and angular resolution can be achieved.\\


\begin{acknowledgments}
The author expresses his sincere gratitude to Harvey Liszt
(National Radio Astronomy Observatory, USA) for generously sharing the analytical results. The author also acknowledges support
from the Fondecyt postdoctoral project (project id: 3250070, 2025)
\end{acknowledgments}

\bibliography{sample701}{}
\bibliographystyle{aasjournalv7}

\begin{appendix}
----------------------------------------

\section{Turbulence velocity fields}\label{Appendix_1}

\begin{figure*}[!ht]
\centering
\includegraphics[width=2.5in,height=2.3in,angle=0]{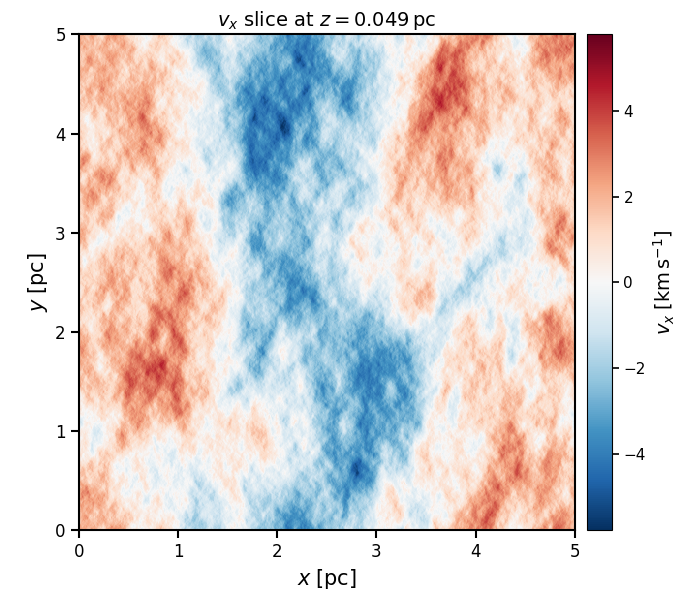}\includegraphics[width=2.5in,height=2.3in,angle=0]{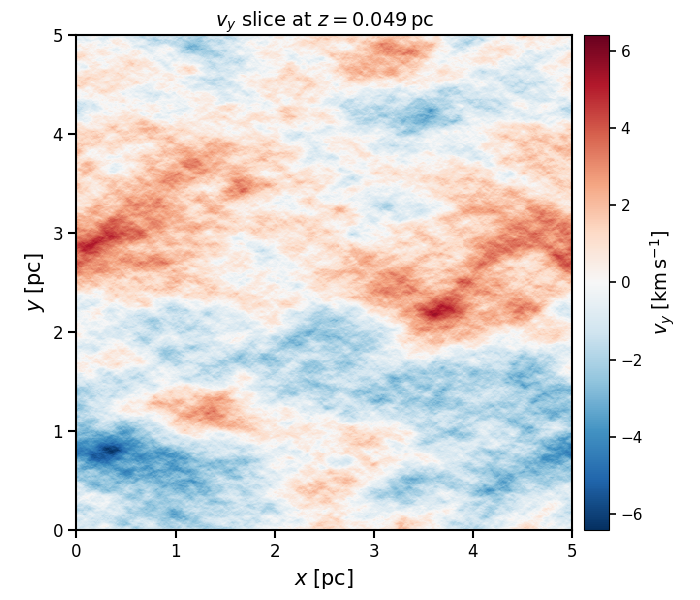}\includegraphics[width=2.5in,height=2.3in,angle=0]{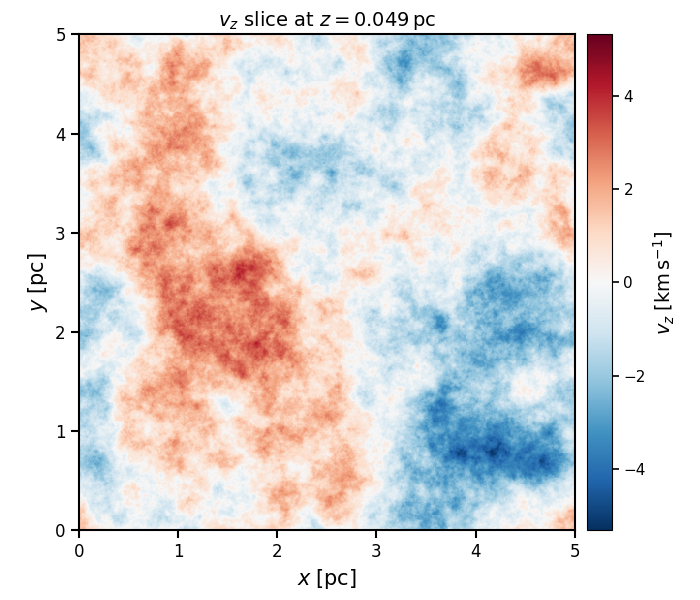}\\
	\caption{Slices (at $z$ = 0.049 pc) of the synthetic turbulent velocity field showing the \(v_x\), \(v_y\), and \(v_z\) components (left to right). The \(5~\mathrm{pc}\) box is sampled on a \(512^3\) grid, and the turbulent velocity field is normalized to a three-dimensional RMS velocity ($\sigma_{\rm nth,3D})$ of $3.30~\mathrm{km\,s^{-1}}$.}
    \label{fig:fig_A_1}
\end{figure*}

\begin{figure*}[!ht]
\centering
\includegraphics[width=3.6in,height=3.0in,angle=0]{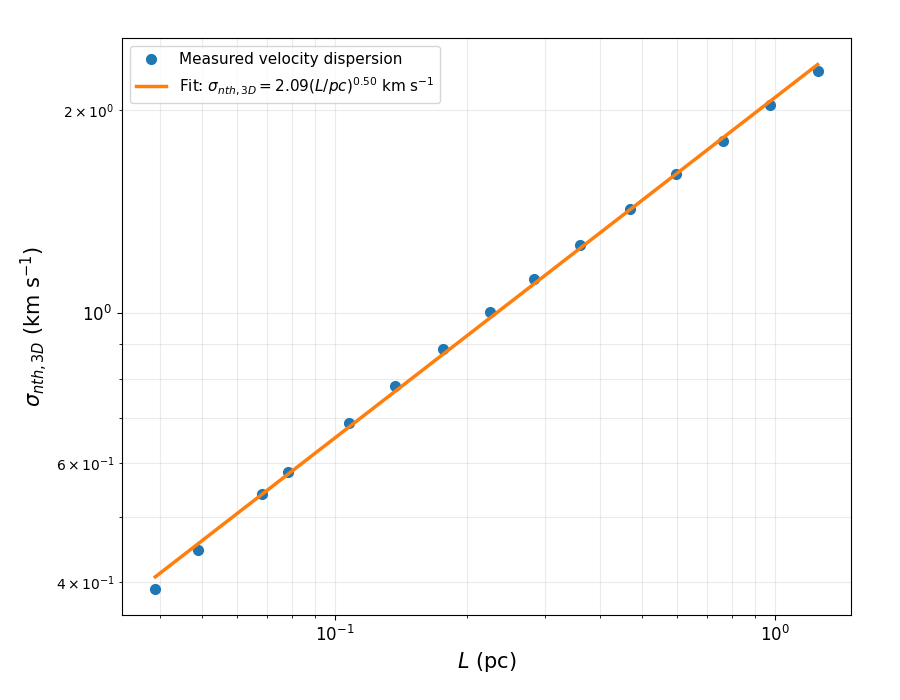}\includegraphics[width=3.4in,height=2.9in,angle=0]{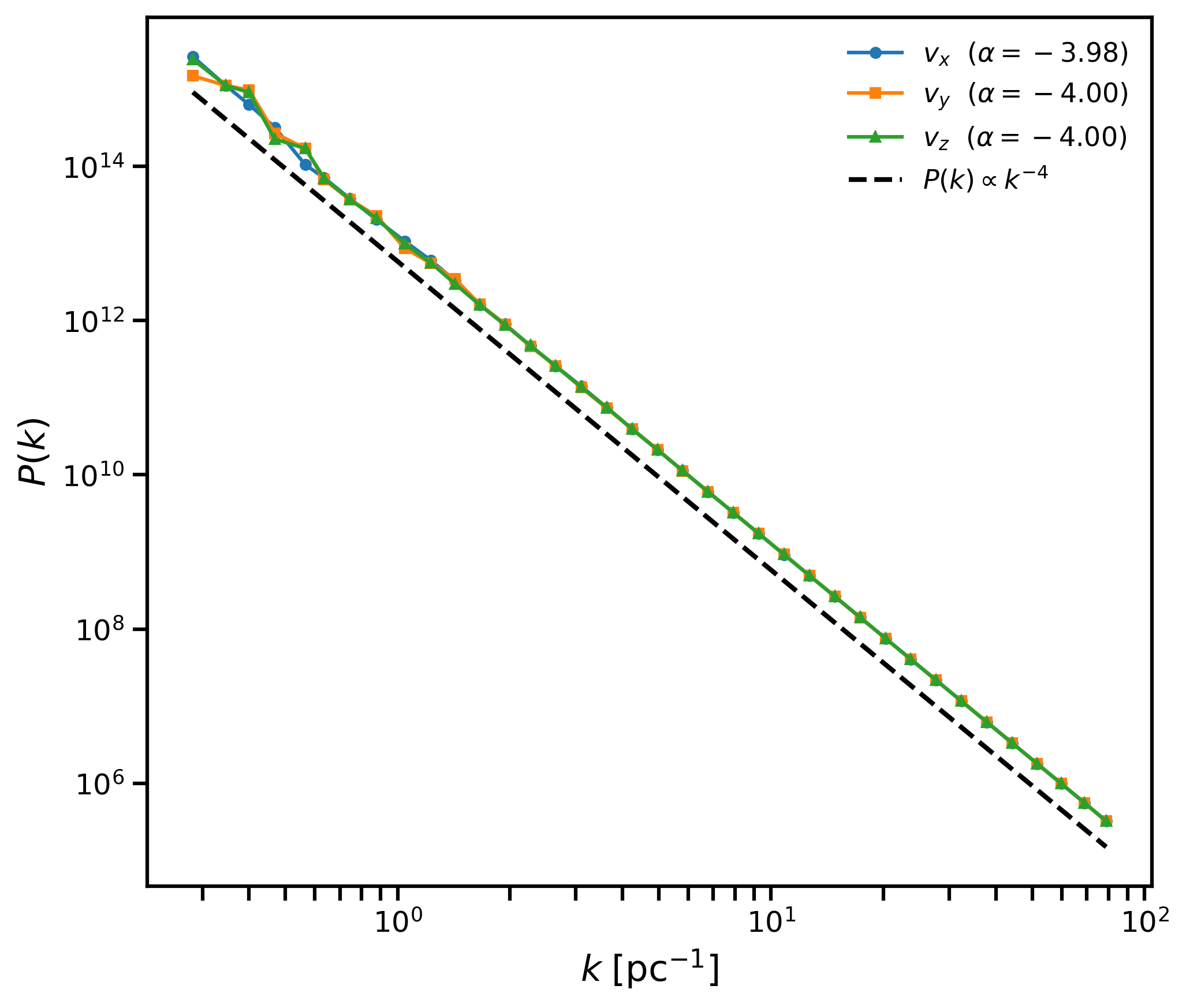}\\
	\caption{Left: Correlation between three dimensional velocity dispersion ($\sigma_{\rm nth,3D}$) and the length scale ($L$). Right: Spherically averaged power spectra of the three velocity components, \(v_x\), \(v_y\), and \(v_z\), as a function of spatial frequency \(k\) in \({\rm pc}^{-1}\). The dashed black line shows the expected Burgers scaling, \(P(k)\propto k^{-4}\), adopted for the initial turbulent velocity field. The spectra extend from the largest scale set by the 5-pc simulation box to the Nyquist-limited smallest spatial scales sampled by the three-dimensional (512$^{3}$) Fourier grid.}
    \label{fig:fig_A_2}
\end{figure*}

We generate synthetic turbulent velocity fields, consisting of the three Cartesian components ($v_x$, $v_y$, and $v_z$), within a $5$-pc simulation box, adopting a Burgers-like turbulent velocity spectrum. The velocity field is normalized to a three-dimensional root-mean-square (RMS) velocity of $\sigma_{\rm nth,3D}=3.30\ \mathrm{km\,s^{-1}}$, representing the volume-averaged RMS velocity over the entire simulation box rather than the velocity dispersion at a particular spatial scale. We adopt this normalization so that the resulting relationship between the one-dimensional velocity dispersion ($\sigma_{\rm nth,1D}$) and spatial scale ($L_\text{los}$) is broadly consistent with the observational as well as theoretical evidence of linewidth--size relation \citep{2022ApJ...930...76K,2023PASA...40...46K,
2025A&A...694L..11K,2026ApJ..1007..138H}. Slices through the three velocity components at $z=0.049\ \mathrm{pc}$ are shown in Fig.~\ref{fig:fig_A_1}. The left panel of Fig.~\ref{fig:fig_A_2} shows the variation of the three-dimensional velocity dispersion with the size of the subregions extracted from the synthetic velocity cube. At each spatial scale, we calculate the velocity dispersion within non-overlapping sub-cubes and adopt the median value across the sub-cubes. We then fit the resulting velocity dispersion--size relation with a power law, $\sigma_{\rm nth,3D}(L)=A(L/\mathrm{pc})^\alpha$, where $A$ is the normalization in $\mathrm{km\,s^{-1}}$ at $L=1\ \mathrm{pc}$ and $\alpha$ is the power-law index. The fitted normalization is $A=2.09\ \mathrm{km\,s^{-1}}$, and the fitted index is compared with the expected Burgers-like scaling of $\alpha\approx0.5$. In the spatially correlated sub-cube analysis, the linewidth–size correlation is recovered down to scales close to the numerical resolution limit. This is because the velocity dispersion is calculated by averaging over spatially adjacent, correlated computational cells within each sub-cube, thereby retaining the spatial correlations of the underlying turbulent velocity field up to the beam resolution. The right panel of Fig.~\ref{fig:fig_A_2} presents the spherically averaged power spectra of the three velocity components, $v_x$, $v_y$, and $v_z$, as a function of the three-dimensional spatial frequency, $k=\sqrt{k_x^2+k_y^2+k_z^2}=1/\lambda$, in units of $\mathrm{pc}^{-1}$. The dashed line represents the expected Burgers-like power-law scaling, $P_v(k)\propto k^{-4}$, adopted in constructing the synthetic velocity field. For the $5$-pc simulation box, the fundamental spatial frequency is $k_{\rm min}=1/L_{\rm box}=0.2\ \mathrm{pc}^{-1}$. The one-dimensional Nyquist frequency of the $512^3$ grid is $k_{\rm Nyq}=1/(2\Delta x)=51.2\ \mathrm{pc}^{-1}$, where $\Delta x=L_{\rm box}/512$ is the grid spacing. Consequently, the maximum radial spatial frequency in the three-dimensional Fourier grid is $k_{\rm max}=\sqrt{3}\,k_{\rm Nyq}\approx88.7\ \mathrm{pc}^{-1}$.\\

\section{Observed and synthetic column density profile}\label{Appendix_5}

\begin{figure*}[!htb]
\centering
\includegraphics[width=3.6in,height=3.0in,angle=0]{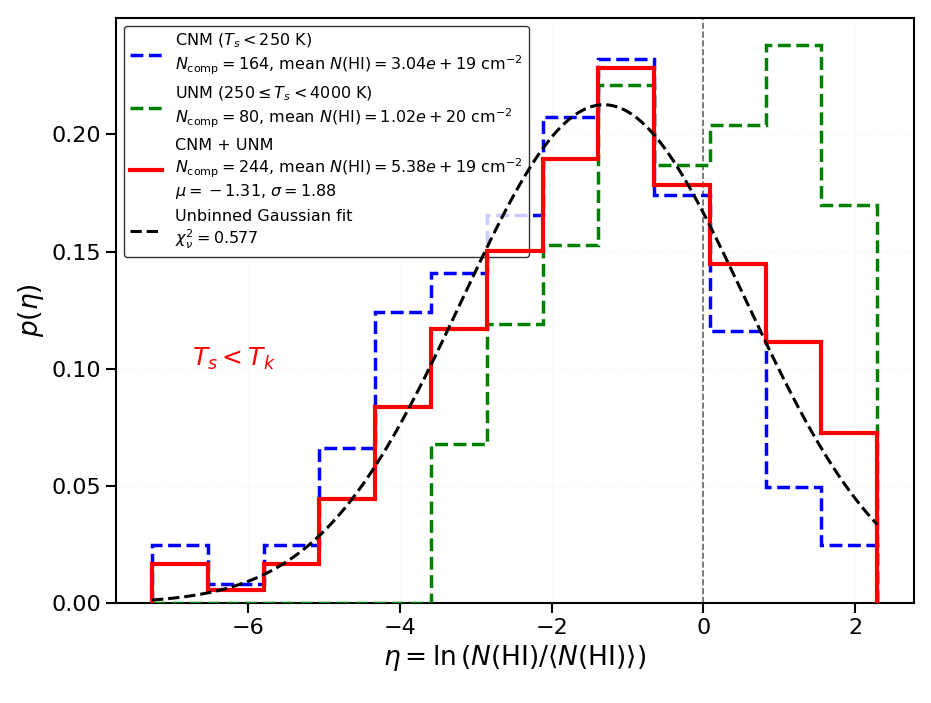}\includegraphics[width=3.6in,height=3.0in,angle=0]{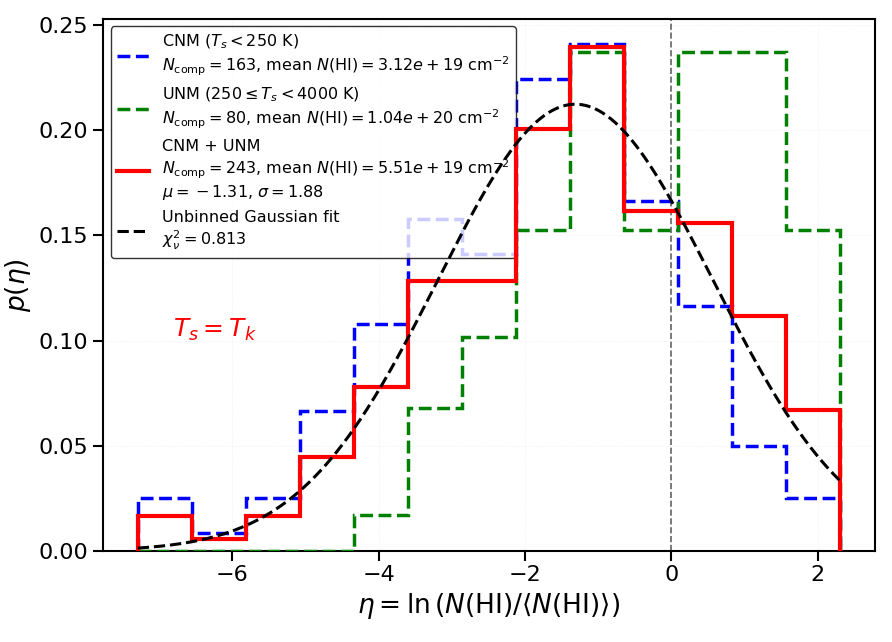}\\
	\caption{Column density ($N$[H{\sc i}]) PDFs of the CNM (blue dashed line) and UNM (green dashed line) for the two cases, $T_\text{s}$ $<$ $T_\text{k}$ and $T_\text{s}$ $=$ $T_\text{k}$. The solid red line represents the combined PDF of the CNM and UNM, while the black dashed line shows the corresponding Gaussian fit. The $x$-axis is normalized by the mean H{\sc i} column density ($<(N$[H{\sc i}]$)>$) \citep{koley2026gasphasedistributionneutral}.}
    \label{fig:fig_B_1}
\end{figure*}

\begin{figure*}[!ht]
\centering
\includegraphics[width=3.3in,height=2.7in,angle=0]{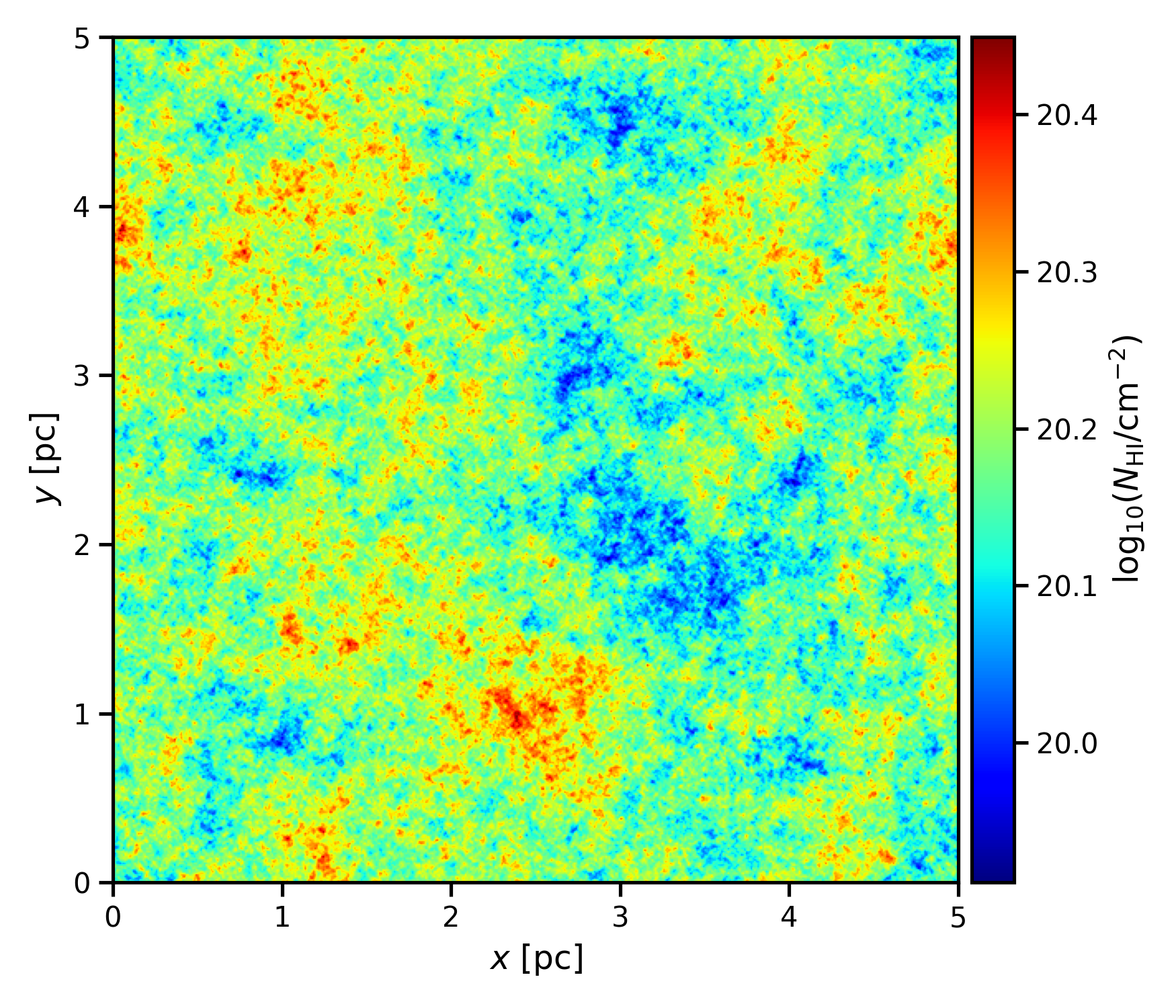}\includegraphics[width=3.3in,height=2.7in,angle=0]{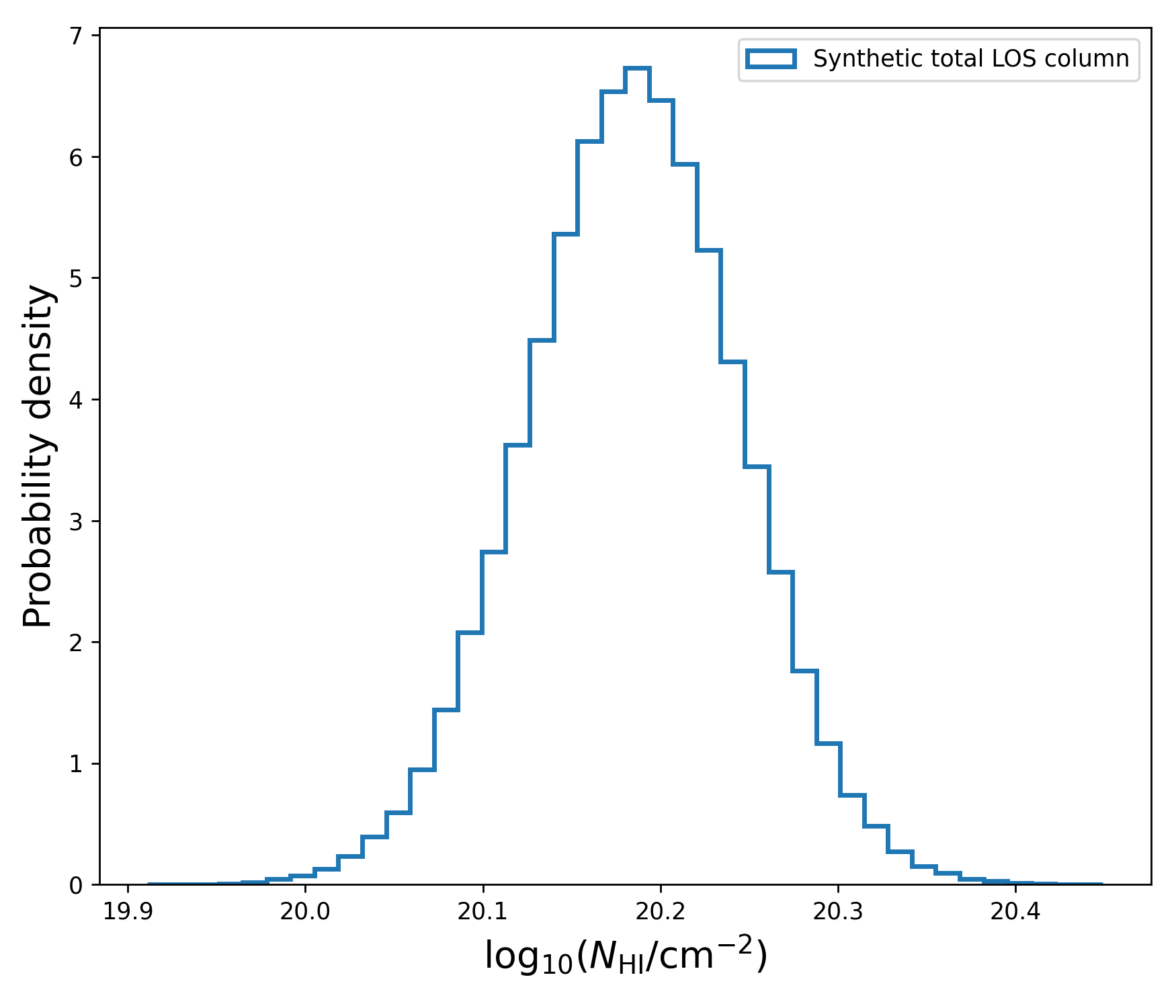}\\
\caption{Projected synthetic H{\sc i} column density map and the histogram plot in the observed region.}
\label{fig:fig_B_2}
\end{figure*}

The column-density probability distribution function (PDF) is expected to follow an approximately log-normal distribution in turbulence-dominated systems \citep{2015ApJ...808...48B,2017ApJ...834L...1B,2019ApJ...881L..15A,2017ApJ...834L...1B,2018ApJ...863..118B,2019ApJ...879..129B}. Observational studies have shown that the density PDFs of the neutral interstellar medium are generally close to log-normal, whereas molecular clouds with significant gravitational influence can develop power-law tails \citep{2015A&A...578A..29S,2015ApJ...811L..28B,2020A&A...634A.139W,2022A&A...666A.165S}. In our simulation, we adopt a log-normal column-density PDF motivated by the results of \cite{koley2026gasphasedistributionneutral}, where they found that the combined CNM+UNM column-density PDF is well described by an approximately log-normal distribution. The mean column density ($<N[\text{H{\sc i}]}>$) of the combined CNM+UNM distribution is $\sim$ $5.5\times10^{19}$ cm$^{-2}$, with a dispersion of 1.88 in logarithmic space in both cases where $T_\text{s}$ is less than or equal to $T_\text{k}$. This is illustrated in Fig. \ref{fig:fig_B_1}. And the synthetic column density distribution and its PDF is shown in Fig. \ref{fig:fig_B_2}.\\

\section{Observed and synthetic thermal pressure profile}\label{Appendix_4}

The thermal pressure adopted in this work is based on the study of \cite{2011ApJ...734...65J}, who investigated the channel wise ionization balance of [C{\sc i}] and [C{\sc ii}] spectral lines along sightlines toward 89 bright stars. Using the rotational temperature ($T_{\text{rot}}$) derived from H$_{2}$, they obtained a log-normal distribution of the thermal pressure ($P_{\text{th}}$), with a median value of $\sim$ 3800 K cm$^{-3}$. In cases where direct measurements of [C{\sc ii}] were unavailable, alternative tracers, such as [O{\sc i}] and [Si{\sc ii}], were used to constrain the ionization balance. Since H$_2$ is preferentially detected in cold, molecular-rich environments, the resulting pressure distribution is expected to be biased toward CNM conditions. Although the derived thermal pressure spans $\sim10^{2.5}$--$10^{4.5}$ K cm$^{-3}$, the lower and upper extremes were excluded in their analysis because they correspond to pressures below the theoretical lower limit required for CNM stability and to exceptionally high pressures associated with regions near H{\sc ii} regions, respectively \citep{2003ApJ...587..278W}. The observed log-normal distribution of $P_{\text{th}}$ weighted by the H{\sc i} column density ($N$[H{\sc i}]) is expressed as \\

\begin{equation}
\frac{dN(\text{H{\sc i}})}{d(P_\text{th}/k_\text{B})}
=
\frac{2.30\times10^{23}}
{(P_\text{th}/k_\text{B})\ln(10)}
\exp\left[
-\frac{
\left[\log_{10}(P_\text{th}/k_\text{B})-3.58\right]^2
}{
2(0.175)^2
}
\right]
\,\mathrm{cm}^{-2}\,(\mathrm{K\,cm}^{-3})^{-1}.
\end{equation}

\begin{figure}[!ht]
\centering
\includegraphics[width=3.6in,height=2.8in,angle=0]{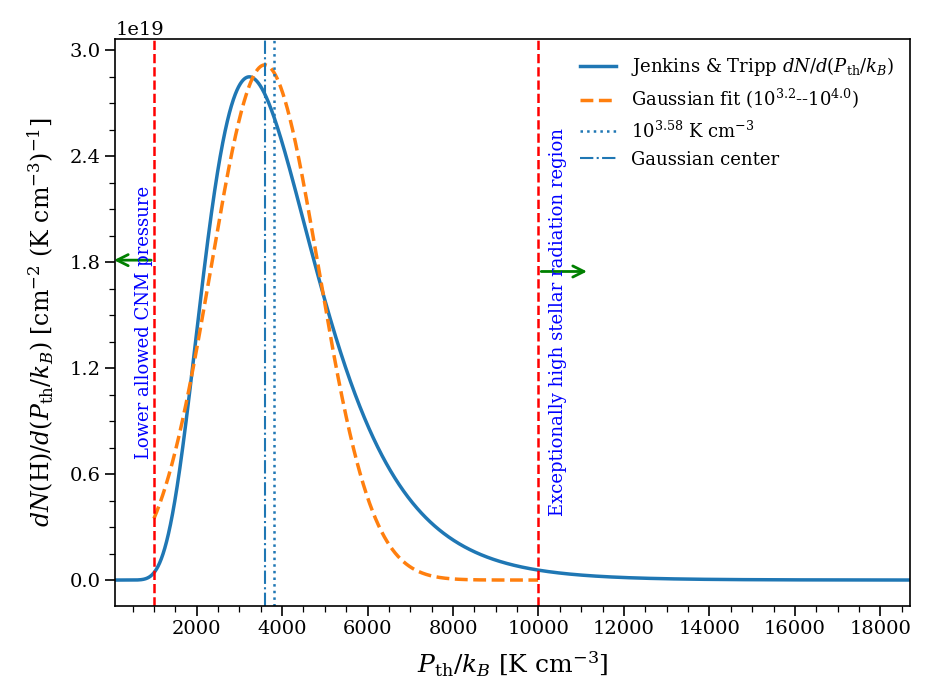}
	\caption{Observed thermal pressure ($P_\text{th}$) profile of the cold neutral medium (CNM) obtained from the work of \cite{2011ApJ...734...65J}. The blue solid line represents the observed profile, while the orange dashed line shows the Gaussian fit to the data points lying between the two red vertical dashed lines, which mark the lower allowed CNM pressure and the region affected by exceptionally high stellar radiation, respectively. The median thermal pressure of the observed profile is $\sim$ 10$^{3.58}$ K cm$^{-3}$.}
    \label{fig:fig_C_1}
\end{figure}

\begin{figure*}[!ht]
\centering
\includegraphics[width=3.4in,height=2.8in,angle=0]{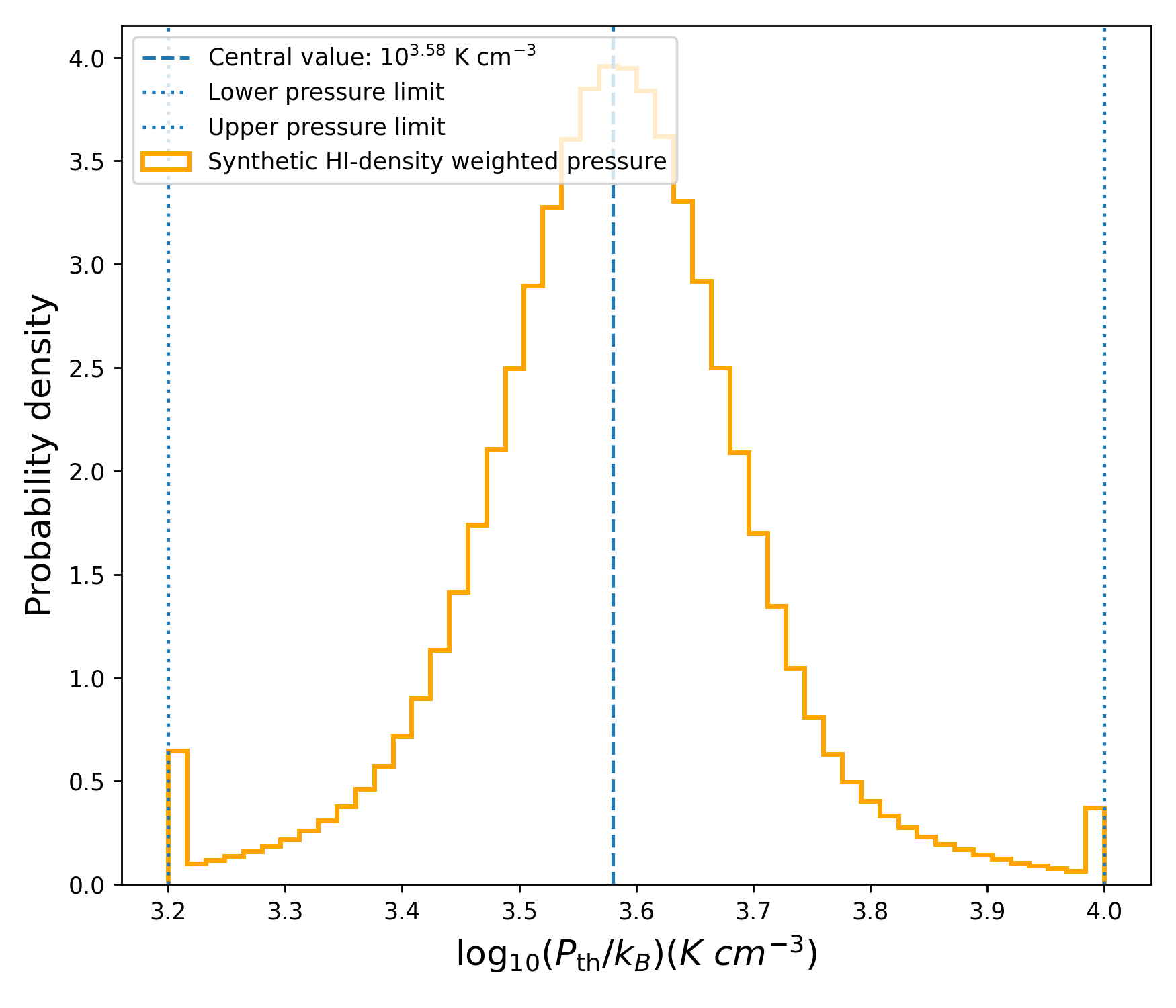}\includegraphics[width=3.4in,height=2.75in,angle=0]{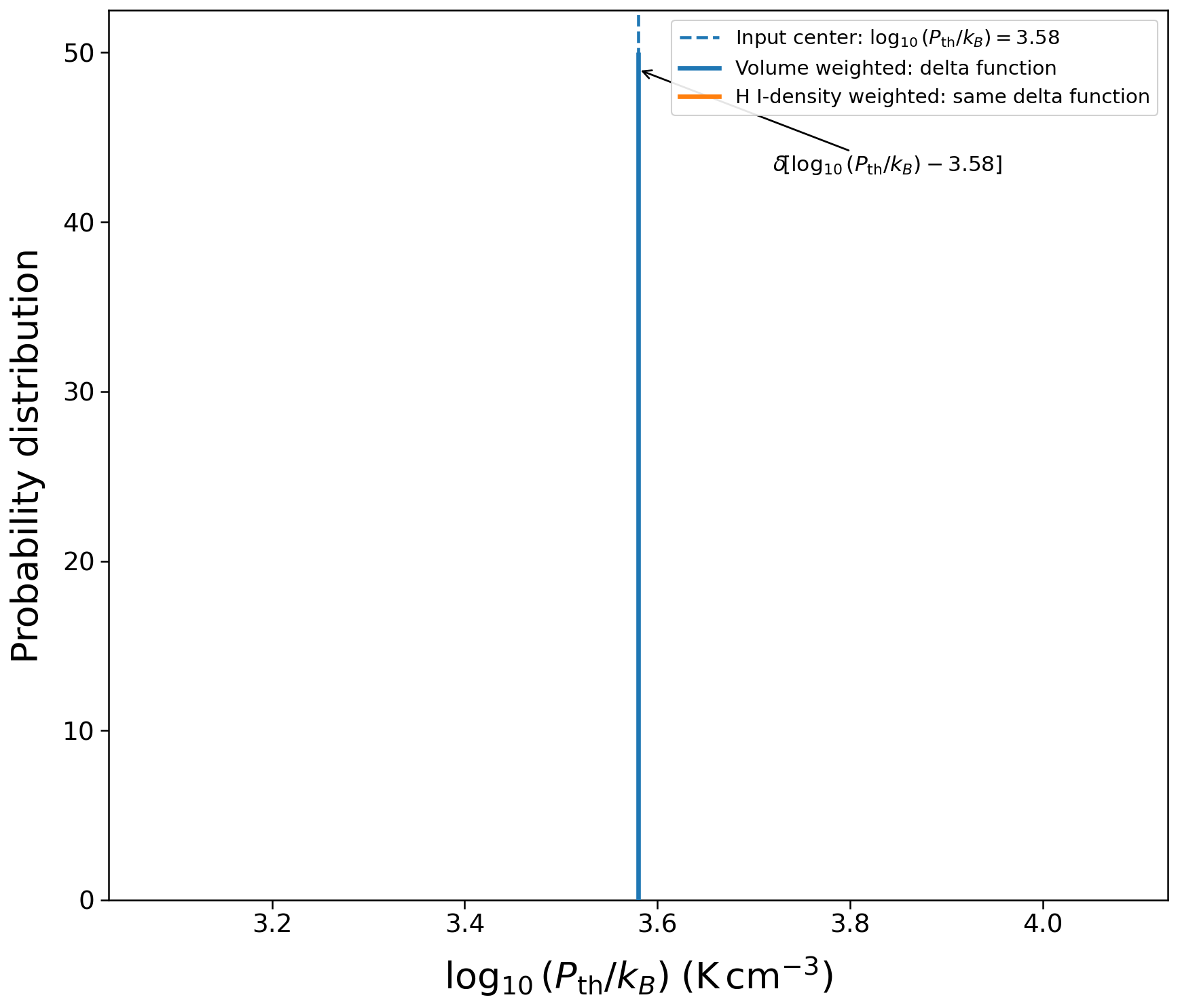}\\
	\caption{Left: Synthetic H{\sc i}-density-weighted pressure distribution in the simulated region for the variable thermal pressure ($P_\text{th}$) case. The median pressure is exactly $10^{3.58}\,\mathrm{K\,cm^{-3}}$, with the lower and upper limits clipped at $10^{3}$ and $10^{4}\,\mathrm{K\,cm^{-3}}$, respectively. Right: Synthetic H{\sc i}-density-weighted pressure distribution in the simulated region for the fixed thermal pressure ($P_\text{th}$) case.}
    \label{fig:fig_C_2}
\end{figure*}

Here, $k_\text{B}$ is the Boltzmann constant equals to 1.38 $\times$ 10$^{16}$ erg K$^{-1}$. The observed $P_\text{th}$ profile obtained from the work of \cite{2011ApJ...734...65J} is shown in the left panel of Fig. \ref{fig:fig_C_1}. The median value of $P_\text{th}$ is $\sim 3800$ K cm$^{-3}$. In the figure, the two vertical dashed red lines indicate the allowed pressure range of the CNM and the region affected by exceptionally high stellar radiation, respectively. We fit the data points lying within these two limits (10$^{3.2}$ to 10$^{4.0}$ K cm$^{-3}$) with a Gaussian profile. However, even after excluding the two extreme ends of the distribution, the observed profile still deviates from a Gaussian (normal) distribution, indicating that the pressure distribution is not perfectly described by a single Gaussian. We adopted this observed thermal pressure distribution (between 10$^{3.2}$ to 10$^{4.0}$ K cm$^{-3}$) for our simulated datasets for one case (varying thermal pressure) and for another case (fixed thermal pressure) we take the median value of the thermal pressure for the entire 5 pc simulated region. These two adopted pressure profiles are shown in Fig. \ref{fig:fig_C_2}.\\

\section{Simulated density and temperature fields}\label{Appendix_2}
\begin{figure*}[!ht]
\centering
\includegraphics[width=7.5in,height=2.5in,angle=0]{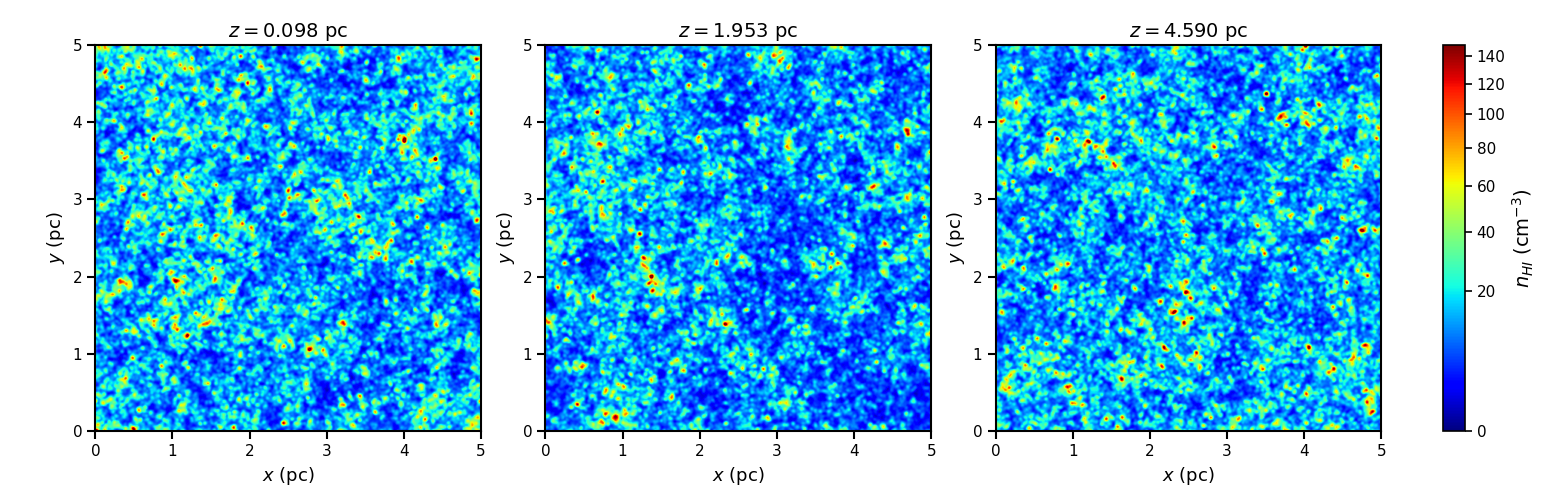}\\
	\caption{Synthetic hydrogen number density ($n_{\mathrm{H}}$) distributions in three slices along the line-of-sight direction, located at $z = 0.098$, $1.953$, and $4.590~\mathrm{pc}$.}
    \label{fig:fig_C_3_1}
\end{figure*}

\begin{figure*}[!ht]
\centering
\includegraphics[width=7.8in,height=2.7in,angle=0]{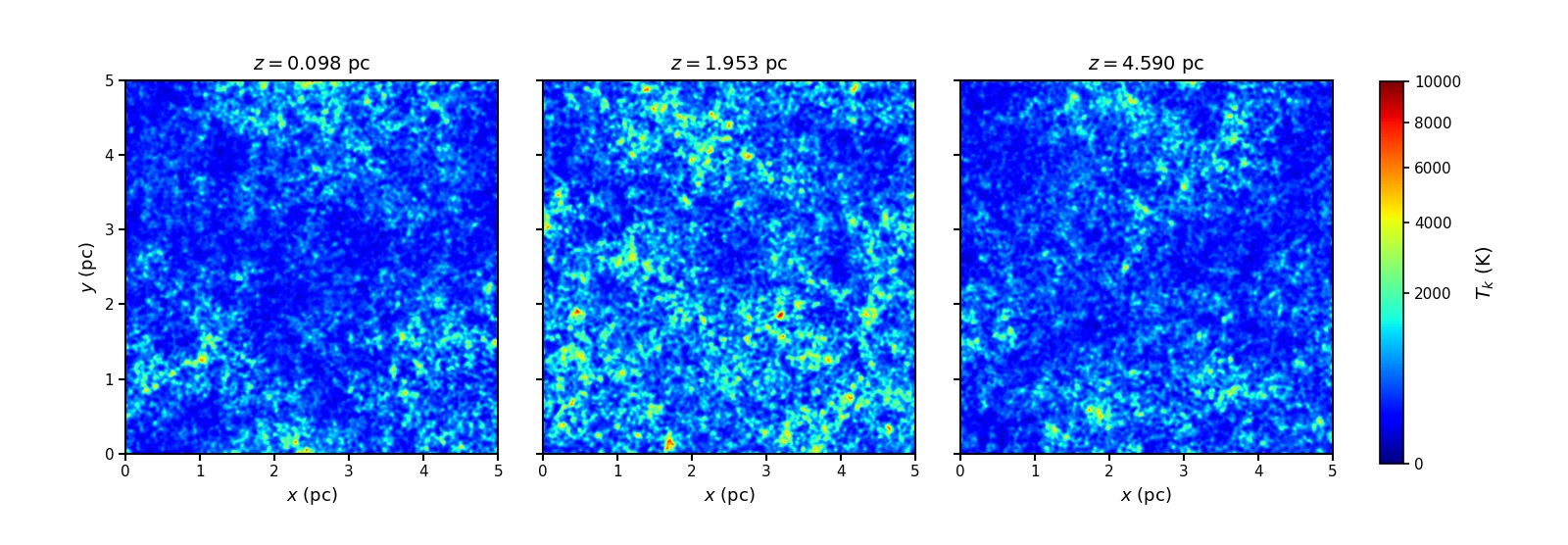}\\\includegraphics[width=7.8in,height=2.7in,angle=0]{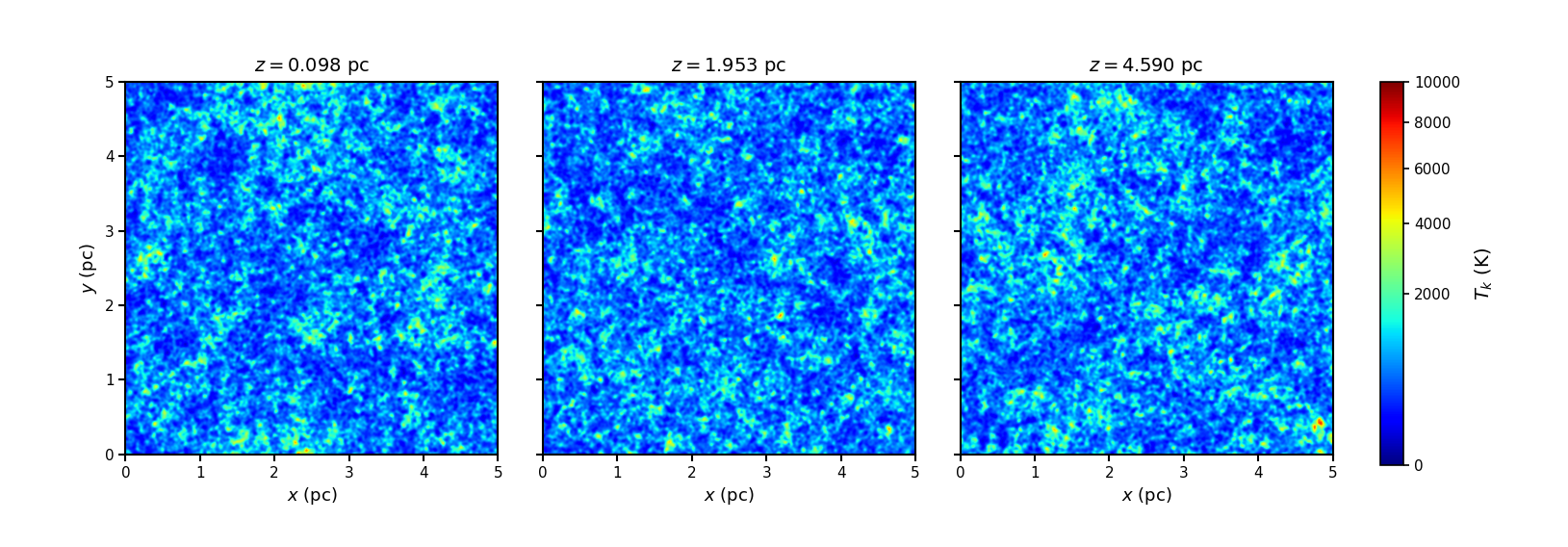}
	\caption{Upper: Synthetic temperature ($T_\text{k}$) distributions in three slices along the line-of-sight direction, located at $z = 0.098$, $1.953$, and $4.590~\mathrm{pc}$ for the variable $P_\text{th}$ case. Lower: Same but for the fixed $P_\text{th}$ case.}
    \label{fig:fig_C_3_2}
\end{figure*}

We construct a synthetic density field directly correlated with the velocity-compression field derived from the three-dimensional turbulent velocity components. First, we calculate the velocity divergence, $\nabla\cdot\mathbf{v}$, and define the compression field as $-\nabla\cdot\mathbf{v}$. The compression field is then weakly smoothed, mean-subtracted, and normalized to unit standard deviation. We use this normalized field to construct a lognormal density distribution with an initial reference density of $n_\text{HI}$ = 1 cm$^{-3}$, such that converging regions have higher densities and diverging regions have lower densities. The resulting field is then re-normalized to recover the desired mean density ($<n_\text{HI}>$) of 15 cm$^{-3}$. Synthetic hydrogen number density ($n_{\rm H}$) distributions in three slices at different depths along the line-of-sight direction, corresponding to $z = 0.098$, $1.953$, and $4.590$ pc, as shown in Fig. \ref{fig:fig_C_3_1}. We subsequently generate a spatially correlated random field in Fourier space, with a power spectrum proportional to $k^{-3.5}$, to introduce spatially correlated thermal-pressure fluctuations. The logarithmic pressure is assigned according to $\log_{10}(P_{\mathrm{th}}/k_{\mathrm{B}}) = 3.58 + \sigma_{\log P_\text{th}}(n_\text{HI})G$,  where $G$ is a zero-mean, unit-standard-deviation random field and $\sigma_{\log P_\text{th}}(n_\text{HI})$ is a density-dependent dispersion that decreases from approximately $0.30$ dex in diffuse gas to $0.07$ dex in relatively dense gas. The resulting pressure field is then truncated to $10^{3.2}$ $\leq P_{\mathrm{th}}/k_{\mathrm{B}}$ $\leq$ 10$^{4.0}$ K cm$^{-3}$. After generating the thermal-pressure field, we calculate the kinetic temperature in each grid cell using the ideal-gas relation, $T_\text{k,i} = (P_\text{th,i}/k_\text{B})/n_\text{HI,i}$ where $P_\text{th,i}/k_{\text{B}}$ is the thermal pressure divided by Boltzmann's constant and $n_\text{HI,i}$ is the local H{\sc i} number density. The resulting temperature is restricted to the range $10^{0.7}$ $\leq$ $T_\text{k,i}$ $\leq$ 10$^{4.0}$ K. Thus, we obtain two sets of temperature distributions under the following two scenarios: (a) jointly varying the thermal pressure and density fields, and (b) varying the density field while keeping the thermal pressure fixed. Synthetic temperature ($T_{\rm k}$) distributions in three slices at different depths along the line of sight, corresponding to $z = 0.098$, $1.953$, and $4.590~\mathrm{pc}$, for the variable and fixed $P_{\rm th}$ cases are presented in Fig. \ref{fig:fig_C_3_2}. Thereafter obtaining the temperature distribution for each cell, we calculated the spin temperature, $T_\text{s}$, from the supplied pressure-dependent tables between $T_\text{k}$ and $T_\text{s}$, using a \texttt{Piecewise Cubic Hermite Interpolating Polynomial (PCHIP)} for interpolation in kinetic temperature and linear interpolation between pressure tables, which we have discussed in the Appendix \ref{Appendix_3}.\\

\section{Correlation between spin and kinetic temperatures}\label{Appendix_3}
\begin{figure}[!ht]
\centering
\includegraphics[width=3.4in,height=2.9in,angle=0]{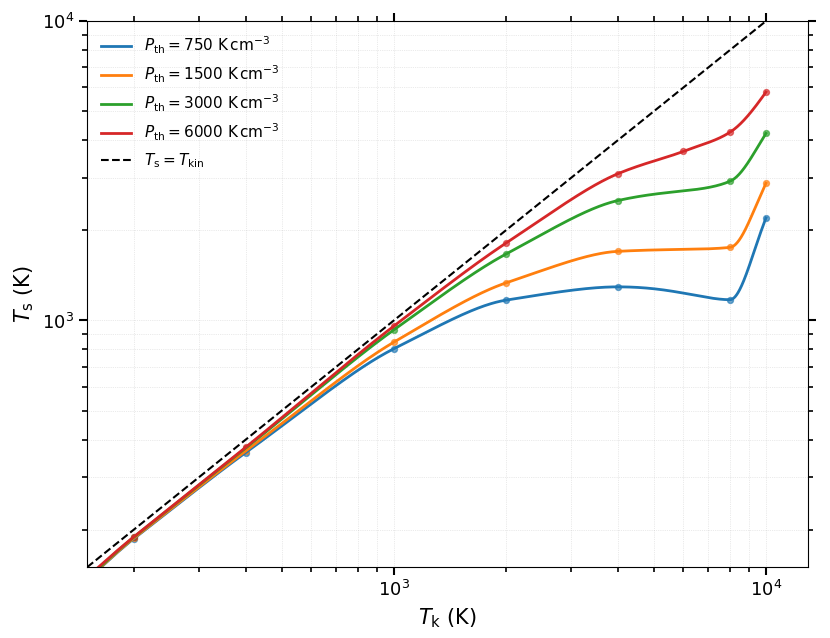}\\
	\caption{Correlation between spin temperature ($T_\text{s}$) and kinetic temperature ($T_\text{k}$) in different thermal pressures ($P_\text{th}$) obtained form the work of \cite{2001A&A...371..698L} when the effect of Lyman-$\alpha$ photon is minimal.}
    \label{fig:fig_E_1}
\end{figure}

\cite{2001A&A...371..698L} developed a theoretical model describing the relationship between the spin temperature ($T_{\mathrm{s}}$) and the kinetic temperature ($T_{\mathrm{k}}$) of H{\sc i} gas under typical Galactic interstellar medium (ISM) conditions. The spin temperature determines the relative populations of the two hyperfine levels of the ground state of the H{\sc i} atom. These populations are governed by several mechanisms, including Lyman-$\alpha$ radiation, collisions between H{\sc i} atoms, and collisions with electrons and ions. The resulting $T_{\mathrm{s}}$--$T_{\mathrm{k}}$ relationship depends on the thermal pressure ($P_{\mathrm{th}}$) of the neutral ISM and the strength of the Lyman-$\alpha$ radiation field through the Wouthuysen--Field (WF) effect. In the cold neutral medium (CNM), frequent collisions ensure that $T_{\mathrm{s}} \approx T_{\mathrm{k}}$, making the influence of Lyman-$\alpha$ radiation relatively minor. In contrast, in the warm neutral medium (WNM), $T_{\mathrm{s}}$ can be significantly lower than $T_{\mathrm{k}}$ in the absence of the WF effect, whereas a strong Lyman-$\alpha$ radiation field can raise $T_{\mathrm{s}}$ to values comparable to $T_{\mathrm{k}}$ \citep{1958PIRE...46..240F,2020ApJS..250....9S}. Accordingly, \cite{2001A&A...371..698L} calculated the $T_{\mathrm{s}}$--$T_{\mathrm{k}}$ relationship for different thermal pressures and strengths of the Lyman-$\alpha$ radiation field. As most of the gas in our simulation box is in the CNM and UNM phases, we do not expect a significant difference between the spin temperature ($T_{\rm s}$) and the kinetic temperature ($T_{\rm k}$).  Therefore, we adopt the scenario with a minimal warm fraction (WF) effect for our subsequent analysis. We do not consider the maximum WF case separately, primarily to avoid unnecessarily lengthening the manuscript, as we do not expect the WF contribution to significantly alter our final results.  In Fig. \ref{fig:fig_E_1}, we show the correlation between $T_{\rm s}$ and $T_{\rm k}$ for four different thermal pressure values of 750, 1500, 3000, and 6000~K~cm$^{-3}$ for the case of minimal WF effect, adopted from the work of \cite{2001A&A...371..698L}. \\

\section{Markov Chain Monte Carlo Method}\label{Appendix_F}

To investigate the relationship between the non-thermal velocity dispersion ($\sigma_{\rm nth,1D}$) and the line-of-sight length scale ($L_{\rm los}$), we performed a Bayesian power-law fit using the Markov chain Monte Carlo (MCMC) method. We adopted the following functional form:
\begin{equation}
\sigma_{\rm nth,1D} = A L_{\rm los}^{\alpha},
\end{equation}
where $A$ and $\alpha$ are the normalization and power-law index, respectively. To reduce the correlation between these two parameters during the sampling, we expressed the model in terms of a pivot length scale, $L_{\rm los,pivot}$, as
\begin{equation}
\sigma_{\rm model} =
B\left(\frac{L_{\rm los,true}}{L_{\rm los,pivot}}\right)^\alpha,
\end{equation}
where $B$ represents the model normalization at $L_{\rm los,pivot}$, and $L_{\rm los,true}$ denotes the underlying true line-of-sight length scale associated with each observed data point. We adopted the geometric mean of the observed length scales as the pivot, $L_{\rm los,pivot}=\exp[\langle\ln L_{\rm los}\rangle]$. The normalization in the conventional power-law expression can subsequently be obtained from $A=B/L_{\rm los,pivot}^{\alpha}$.

An important aspect of our fitting procedure is the explicit treatment of measurement uncertainties in the line-of-sight length scale, which are asymmetric. Rather than approximating these uncertainties by a single symmetric error or incorporating them through an effective variance, we introduced a latent true length scale, $L_{{\rm los,true},i}$, for each data point and sampled these quantities simultaneously with the global model parameters $B$ and $\alpha$. The likelihood of the observed length scales was described by a split-normal distribution, in which the lower and upper uncertainties were treated separately. Specifically, defining $\delta L_{{\rm los},i}=L_{{\rm los},i}-L_{{\rm los,true},i}$, we used the lower uncertainty, $\Delta L_{{\rm los},-,i}$, when $L_{{\rm los},i}<L_{{\rm los,true},i}$ and the upper uncertainty, $\Delta L_{{\rm los},+,i}$, otherwise. The corresponding log-likelihood is
\begin{equation}
\begin{split}
\ln\mathcal{L}_{L_{\rm los}} = \sum_i \bigg[
&\frac{1}{2}\ln\left(\frac{2}{\pi}\right)
-\ln(\Delta L_{{\rm los},-,i}+\Delta L_{{\rm los},+,i})\\
&-\frac{1}{2}
\left(\frac{L_{{\rm los},i}-L_{{\rm los,true},i}}
{s_{{\rm los},i}}\right)^2
\bigg],
\end{split}
\end{equation}
where $s_{{\rm los},i}=\Delta L_{{\rm los},-,i}$ for $L_{{\rm los},i}<L_{{\rm los,true},i}$ and $s_{{\rm los},i}=\Delta L_{{\rm los},+,i}$ otherwise. This formulation allows the true length scales to vary within the constraints imposed by their respective asymmetric measurement uncertainties.

For the observed non-thermal velocity dispersions, we adopted a Gaussian likelihood with symmetric uncertainties, $\Delta\sigma_i$. The corresponding log-likelihood is
\begin{equation}
\ln\mathcal{L}_{\sigma} =
-\frac{1}{2}\sum_i
\left[
\frac{(\sigma_{{\rm nth},i}-\sigma_{{\rm model},i})^2}
{\Delta\sigma_i^2}
+\ln(2\pi\Delta\sigma_i^2)
\right],
\end{equation}
where $\sigma_{{\rm model},i}=B(L_{{\rm los,true},i}/L_{\rm los,pivot})^\alpha$. Assuming independent measurement errors in the two observables, the total log-likelihood is given by
\begin{equation}
\ln\mathcal{L} =
\ln\mathcal{L}_{L_{\rm los}}+\ln\mathcal{L}_{\sigma}.
\end{equation}

We adopted uniform priors for the global parameters, with $-20<\ln B<20$ and $-5<\alpha<5$, and a uniform prior for each latent true length scale over the positive interval $10^{-6}<L_{{\rm los,true},i}<10^3$ pc. The posterior probability distribution was then sampled using the affine-invariant ensemble sampler implemented in the \texttt{emcee} Python package. Initial estimates of the normalization and power-law index were obtained from a linear regression in logarithmic space and were used only to initialize the MCMC walkers; the final parameter estimation was performed using the likelihood defined above in linear space. We adopted 48 walkers, with 3000 steps for burn-in followed by 6000 production steps. The number of walkers was increased when necessary to satisfy the dimensionality requirements of the ensemble sampler, given that the sampled parameter vector includes two global parameters and one latent length scale for each data point.

\begin{figure*}[!ht]
\centering
\includegraphics[width=3.2in,height=3.0in,angle=0]{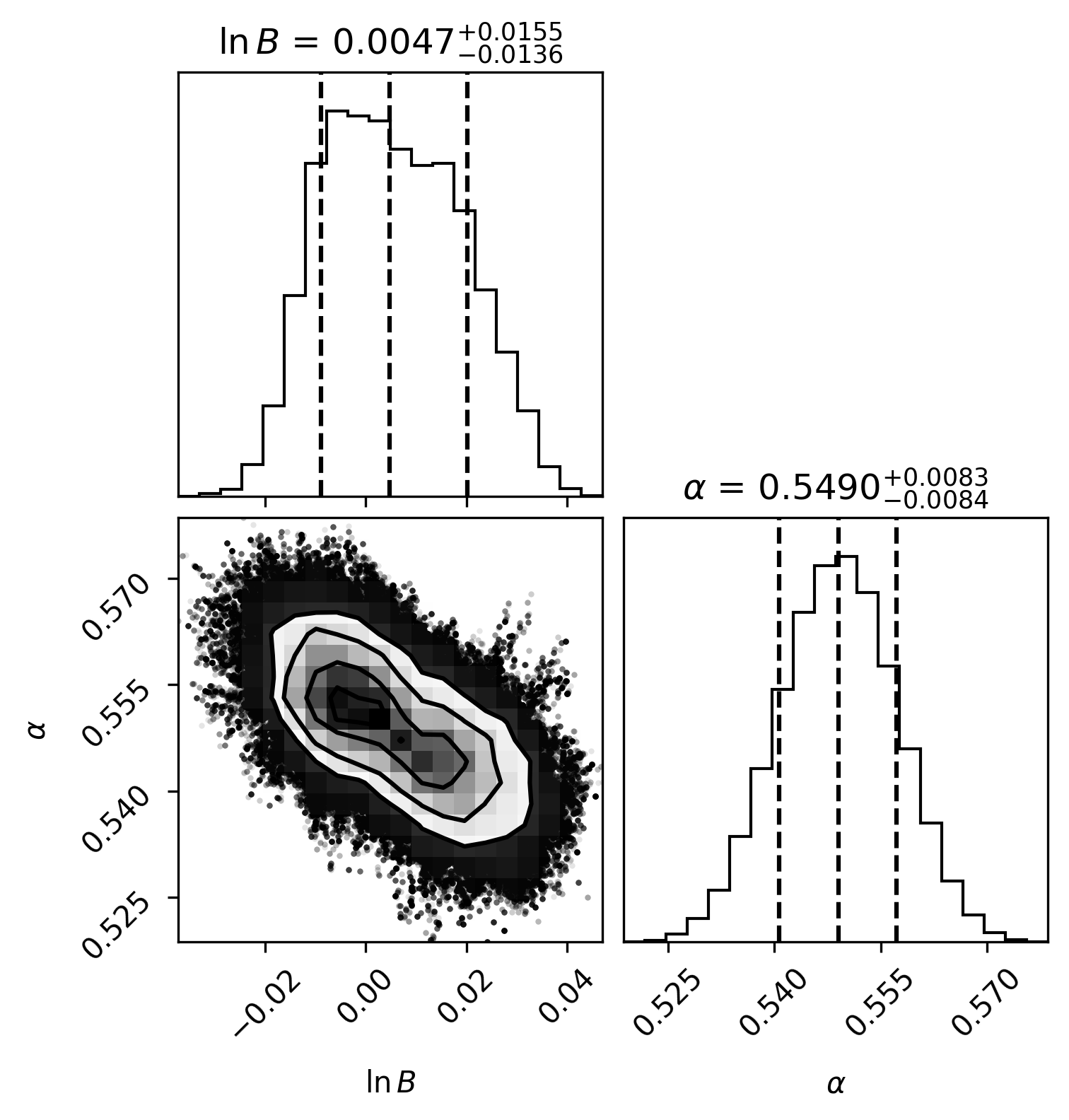}\includegraphics[width=3.2in,height=3.0in,angle=0]{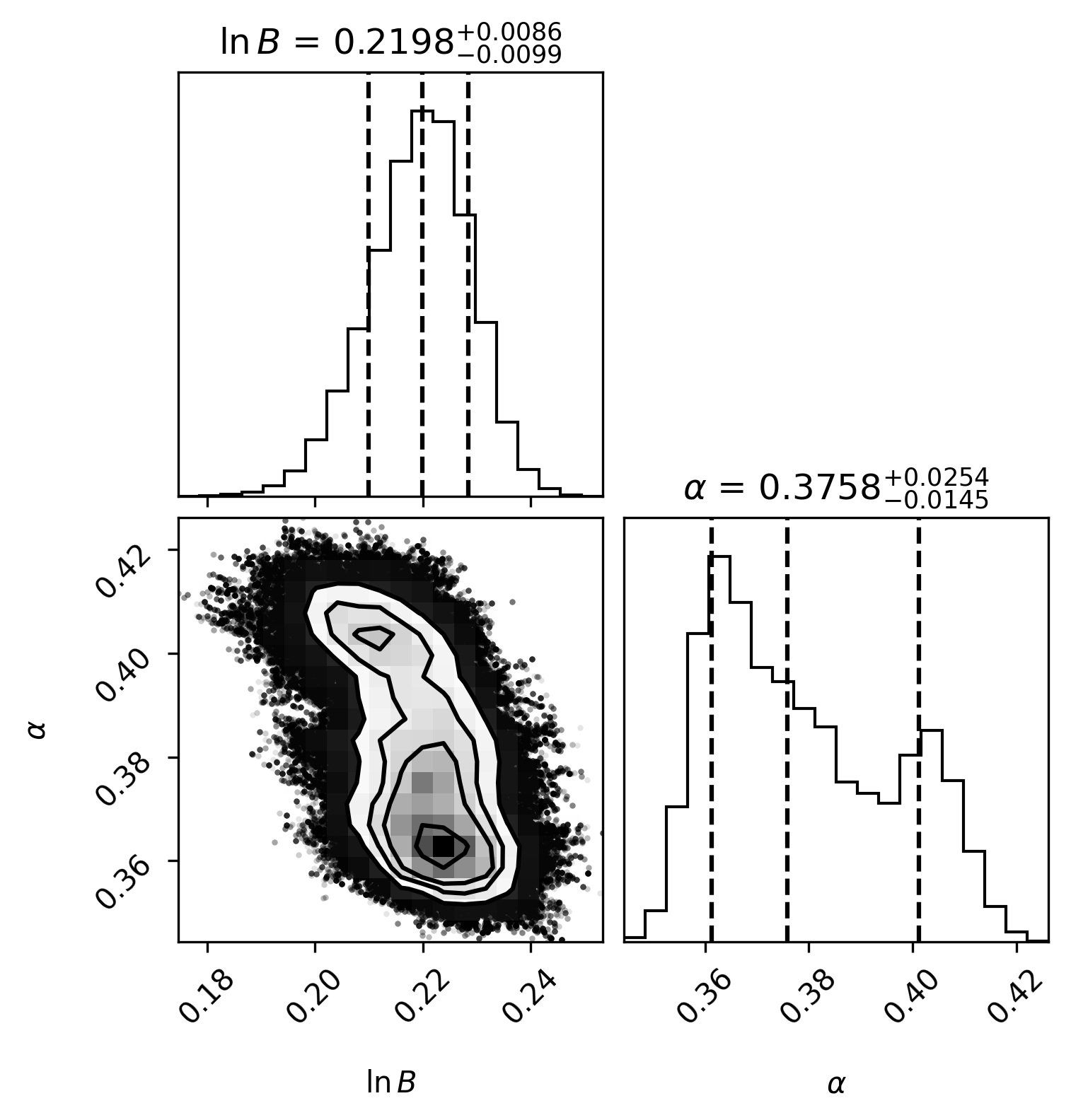}\\
	\caption{Left: MCMC fitting to the linewidth–size relation using unsmoothed emission spectra, assuming variable thermal pressure ($P_{\text{th}}$). Right: Same as the left panel, but using beam-smoothed emission spectra.}
    \label{fig:fig_A_1_1_1_1_1}
\end{figure*}

\begin{figure*}[!ht]
\centering
\includegraphics[width=3.2in,height=3.0in,angle=0]{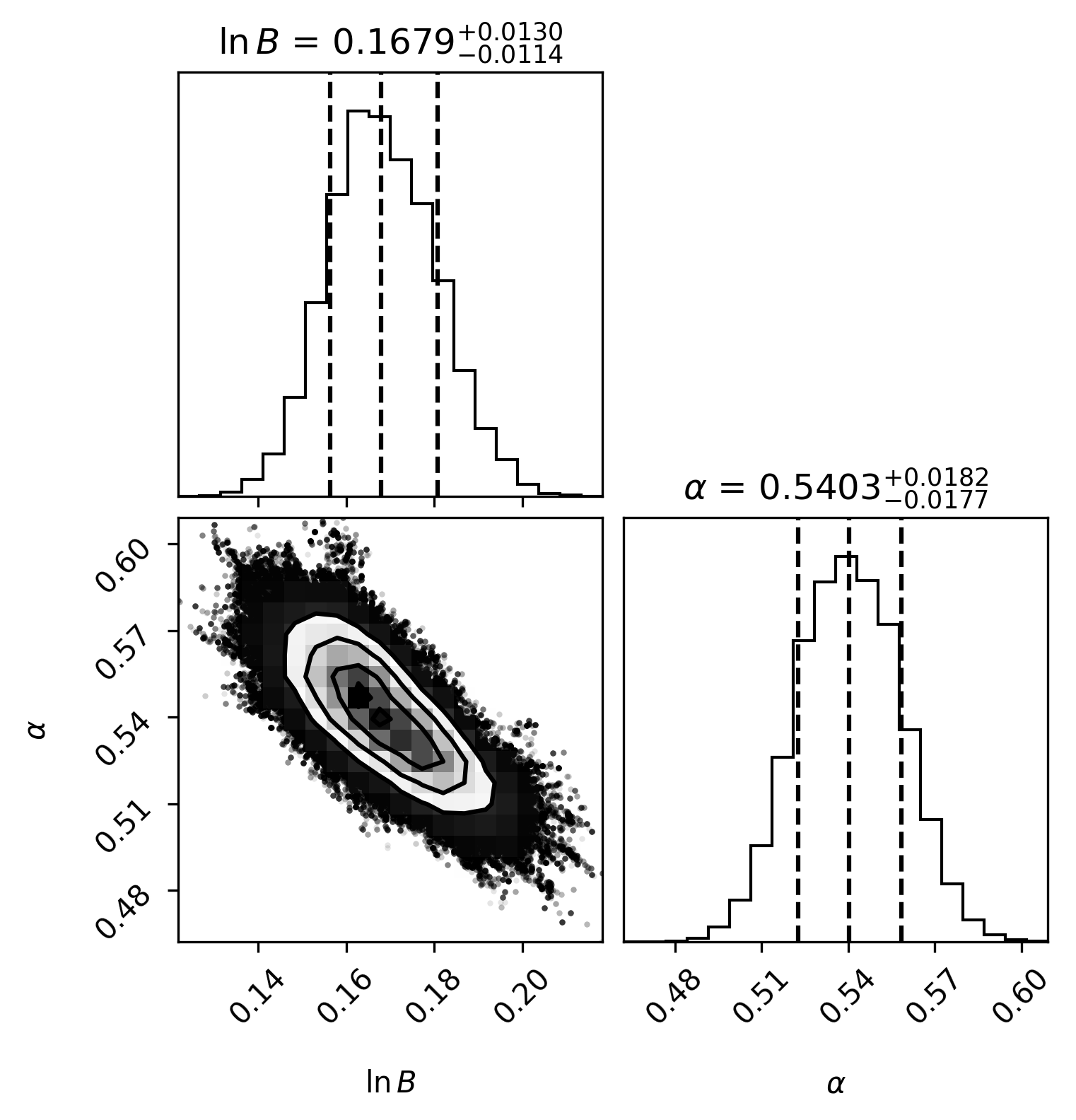}\includegraphics[width=3.2in,height=3.0in,angle=0]{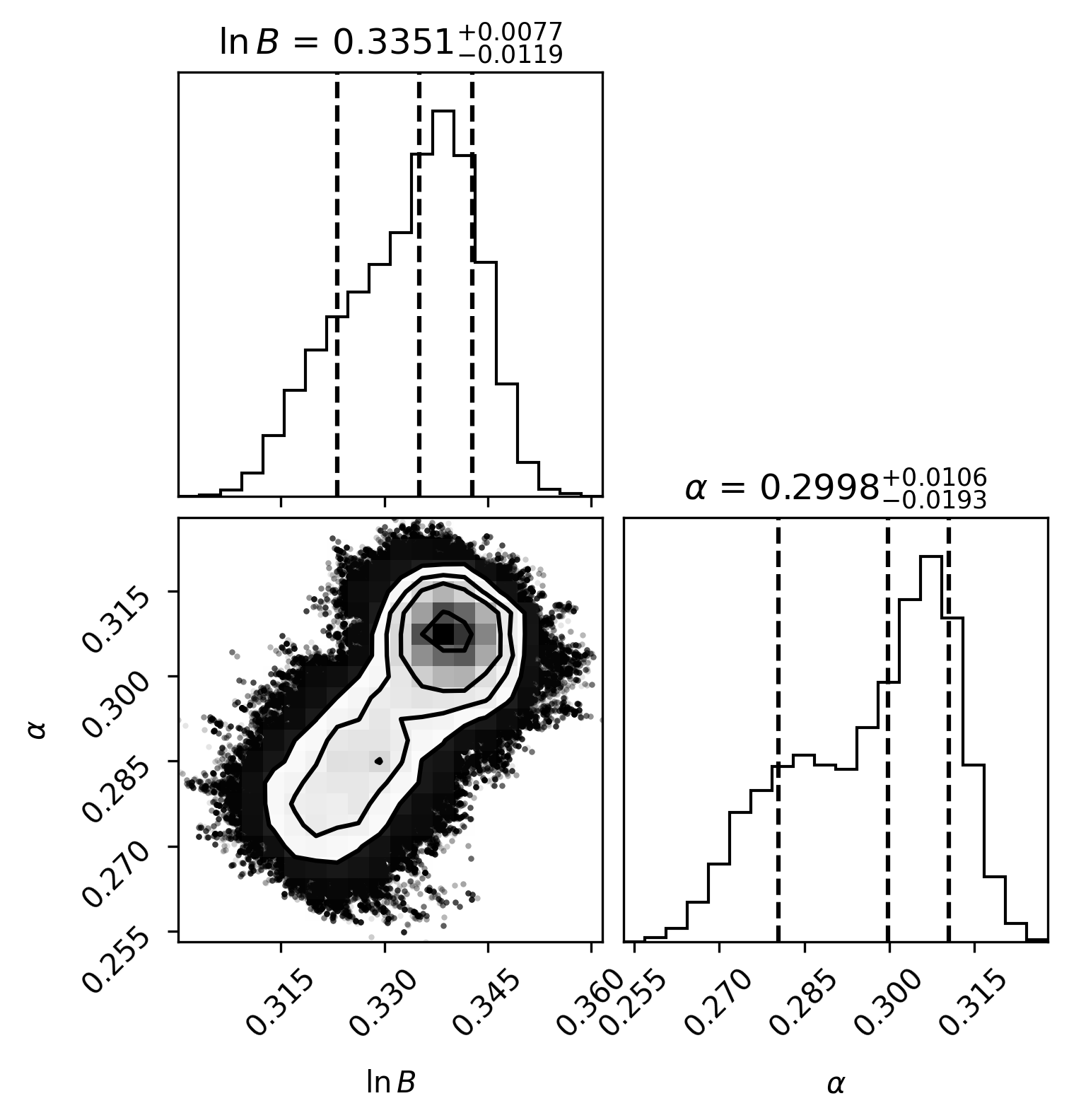}\\
	\caption{Left: MCMC fitting to the linewidth–size relation using unsmoothed emission spectra, assuming a fixed thermal pressure ($P_{\text{th}}$). Right: Same as the left panel, but using beam-smoothed emission spectra.}
    \label{fig_56}
\end{figure*}

Finally, we obtained the posterior distributions of $A$ and $\alpha$ from the MCMC samples. We report the median values as the best-fitting parameters and use the 16th and 84th percentiles to estimate their lower and upper uncertainties, respectively. The resulting posterior samples were also used to construct the median power-law relation and its 68\% credible interval. We fitted the relationship between $\sigma_{\text{nth,1D}}$ and $L_{\text{los}}$ using data points with $L_{\text{los}}>0.10$ pc for four different scenarios using this method: (a) no beam smoothing of the emission spectra with variable thermal pressure; (b) beam-smoothed emission spectra with variable thermal pressure; (c) no beam smoothing of the emission spectra with fixed thermal pressure; and (d) beam-smoothed emission spectra with fixed thermal pressure. All these results are presented in Figs. \ref{fig:fig_A_1_1_1_1_1} and \ref{fig_56}.\\

\end{appendix}



\end{document}